\documentclass[fleqn,usenatbib]{mnras}

\usepackage{newtxtext,newtxmath}
\usepackage{comment}

\usepackage[T1]{fontenc}

\DeclareRobustCommand{\VAN}[3]{#2}
\let\VANthebibliography\thebibliography
\def\thebibliography{\DeclareRobustCommand{\VAN}[3]{##3}\VANthebibliography}

\usepackage{graphicx}	
\usepackage{amsmath}	

\title[BH-Binary Star Scattering]{Runaway and High 
Velocity Stars from Black Hole-Binary Star Scattering}

\author[P. Lu]{
Philip Lu$^{1}$\thanks{E-mail: philiplu11@kias.re.kr}
\\
$^{1}$School of Physics, Korea Institute for Advanced Study, 85 Hoegi-ro, Dongdaemun-gu, Seoul 02455, Republic of Korea\\
}

\date{Accepted XXX. Received YYY; in original form ZZZ}

\pubyear{\the\year{}}

\begin{document}
\label{firstpage}
\pagerange{\pageref{firstpage}--\pageref{lastpage}}
\maketitle

\begin{abstract}
    Hypervelocity stars and runaway stars exceeding the escape velocity threshold have been identified in large astrometric and spectroscopic surveys, and are usually attributed to the Hills mechanism and supernovae. The Milky Way's $\sim 2\times 10^8$ stellar mass black holes provide an additional production channel by scattering and ejecting field binary stars. Here, we explore this possibility by performing 10 million simulations of black hole-binary star encounters with stochastically drawn intrinsic and kinematic parameters in both the bulge and disk regions. Combined with our companion simulation of black hole-single star scattering, the rate of possible runaway stars produced by this mechanism in the local escape velocity range is $\sim6\times10^{-9} \textrm{ yr}^{-1}$. Although this production rate is significantly lower than other channels, black hole scattering could have produced a few tens of runaway stars over the history of the Milky Way. Distinguishing features of this mechanism would be sub-solar mass runaway stars just above the local escape velocity, with orbits tracing back to neither the Galactic center nor to a supernova remnant.
\end{abstract}




\section{Introduction} 
\label{sec:intro}

The origin and population statistics of runaway stars with sufficient velocity to escape the Milky Way have not been completely established. Since the first discovery of an unbound B star by \citet{Brown_2005}, tens of runaway and hypervelocity stars have been confirmed \citep{2014ApJ...787...89B,2018ApJ...865...15S,S5:2019vnd}, and dozens more possible candidates have been identified in the Gaia DR3 dataset \citep{2023AJ....166...12L,2022MNRAS.515..767M,2024A&A...685A.162S}. These stars span a wide range in velocity and stellar type, suggesting a correspondingly wide range in ejection mechanisms \citep{2023AJ....166...12L}. The existence of hypervelocity stars with extreme velocities far exceeding the typical $\sim500-850\textrm{ km/s}$ escape velocity \citep{Piffl:2013mla,2018A&A...616L...9M,2017MNRAS.467.1844R} of the Milky Way was first conjectured by \citet{1988Natur.331..687H}. The proposed Hills mechanism involved the disruption of tight binaries by the supermassive black hole at the Galactic center, resulting in the violent ejection of (usually early-type) stars and the capture of the other binary member. The practical feasibility of this mechanism was strongly supported by \citet{S5:2019vnd}, who discovered that one such hypervelocity star with velocity $\simeq 1750\textrm{ km/s}$ could be traced back to the Galactic center. As an alternative mechanism, stellar-mass black holes (BHs) deep in the potential of the supermassive black hole can scatter single stars at comparable rates and velocities \citep{2008MNRAS.383...86O}.

Another pathway for generating early-type high-velocity stars is from supernovae in binary systems. In particular, core collapse supernovae can forcefully eject their binary companions \citep{1961BAN....15..265B} and accelerate them to velocities up to 500 km/s \citep{2011MNRAS.411.2596S}, below the Galactic escape velocity. Similarly, Type Ia supernovae have been shown in simulations to be capable of ejecting their main sequence and giant companions \citep{2000ApJS..128..615M}. In the double-degenerate case of a white dwarf binary, the surviving white dwarf companion can even exceed 1000 km/s, well above the escape velocity \citep{2018ApJ...865...15S}.

Although much focus has been placed on brighter early-type stars because they are more easily observed, some efforts have been made to classify the population of runaway late-type stars. Using Gaia DR2 data, \citet{2018MNRAS.479.2789B} re-examined the runaway star candidates identified in the LAMOST survey \citep{2015RAA....15.1364L}, finding only one unbound star. Using the expanded Gaia EDR3 dataset combined with other surveys, \citet{2023AJ....166...12L} identified 52 marginally unbound late-type stars, while \citet{2022MNRAS.515..767M} could not find any hypervelocity stars with velocity greater than 700 km/s. A proposed mechanism for generating the observed high-velocity and unbound stars is the disruption of dwarf satellite galaxies \citep{2009ApJ...691L..63A}. Consistent with such an extragalactic origin, orbital tracing has linked some but not all high-velocity and runaway candidates to nearby satellites \citep{2019MNRAS.483.2007E,2022ApJ...933L..13L}.

In this work, we consider the feasibility of BH-binary star scatterings in the Milky Way bulge and disk to generate high-velocity and runaway stars. Compared to the interaction between compact binary systems \citep{2023ApJ...953...19C,2023ApJ...946..104W} or intermediate-mass black holes ($10^3-10^4 M_\odot$) with individual stars \citep{Baumgardt:2006jj}, the scattering between isolated single BHs and field binary star systems should be far more frequent. Along these lines, \citet{Ryu:2022irs} used detailed hydrodynamic simulations to show that heavy stellar binaries could be disrupted through close encounters with a BH, ejecting stars at high velocities. Here we aim to characterize the overall high-velocity and runaway rate through three-body simulations of individual scattering events, modeling in detail the population statistics and scattering parameters.

The organization of this paper is as follows. In Sec.~\ref{sec:scattering}, we set up the scattering formalism and present the relevant population distributions. In Sec.~\ref{sec:numerical}, we describe the technical details of the numerical simulation. In Sec.~\ref{sec:results}, we discuss the results of the simulation and estimate the high-velocity and runaway star generation rate. Conclusions are drawn in Sec.~\ref{sec:conclusions}, and details about the binary and BH drawing, derivations of the kinematic densities, and the accompanying BH-single star simulation can be found in Appendices~\ref{secapp:binary}-\ref{secapp:single}.

\section{Three-body Scattering}
\label{sec:scattering}

\begin{figure}
    \centering
    \includegraphics[width=0.98\linewidth]{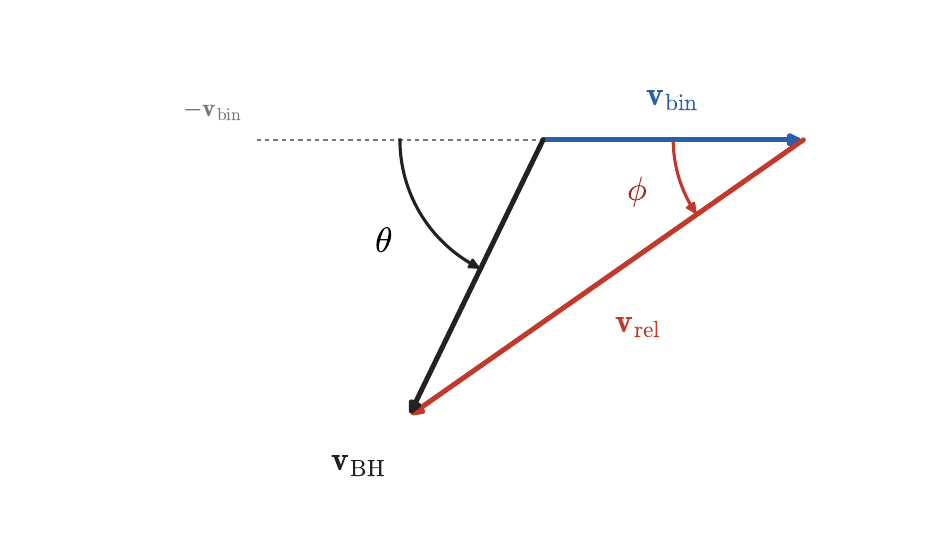}
    \caption{Construction of the relative angle $\phi$ in the binary COM frame and $v_{\rm BH}$ from drawn kinematic parameters $v_{\rm bin}$, $v_{\rm rel}$ and $\theta$.}
    \label{fig:velocitytriangle}
\end{figure}

Here we build up the necessary elements of the BH-binary star scattering, with lengthy or more specific details in the appendices and numerical considerations in the next section. To compute the scattering rate of BHs with binary stars, the population statistics and intrinsic parameters of both types of astrophysical objects need to be modeled. Although the Milky Way has a complicated substructure, we simplify our analysis by considering uniform ``bulge'' and ``disk'' components. That is, the population statistics of the stars and their velocity distributions are modeled on representative numbers for the entire bulge and (inner) disk at a single radius, neglecting subcomponents like a bar or outer disk.

For both the bulge and disk simulations, we draw the parameters of the binary starting from the primary mass based on the initial mass function (IMF) of \citet{2003PASP..115..763C}, checking that the star is indeed a primary star through the multiplicity function of \citet{2021ApJS..253...32W} (see Appendix~\ref{secapp:binary} for details). The period $P$, mass ratio $q=M_2/M_1$, and eccentricity are subsequently drawn following \citet{2017ApJS..230...15M}, and the semimajor axis $a$ can be readily computed from these quantities. Next, the scattering BH mass is drawn using the mass function of \citet{2022ApJ...924...56S} (see Appendix~\ref{secapp:blackhole}).

\begin{figure}
    \centering
    \includegraphics[width=0.98\linewidth]{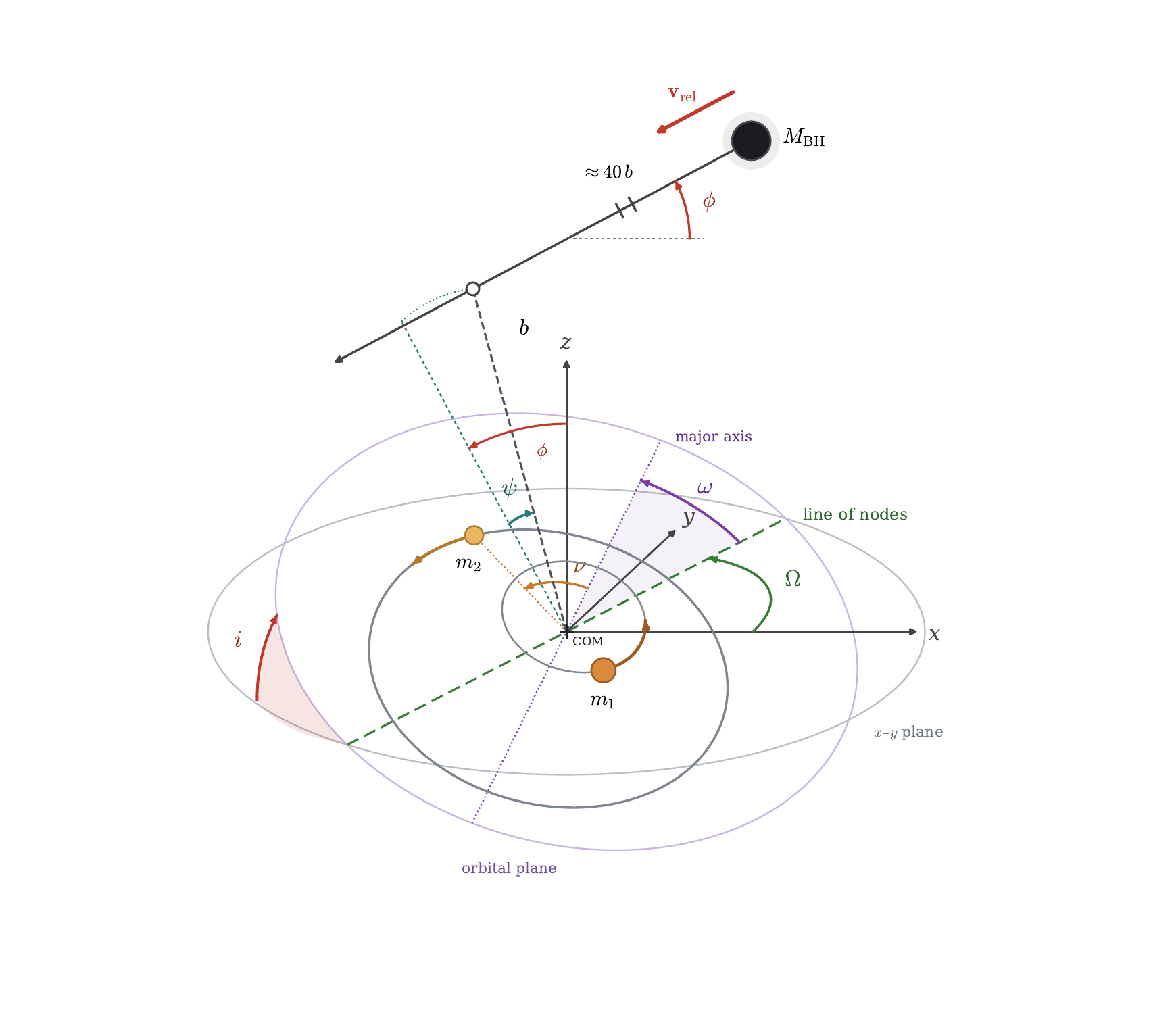}
    \caption{Geometry of the BH-binary star encounter setup. Here, the $x$-axis is aligned along the direction of $\mathbf{v}_{\rm bin}$, with the binary COM at the origin. The orbital plane of the binary is inclined at angle $i$ relative to the $x$-$y$ plane along the line of nodes which lies at an angle $\Omega$ from the $x$-axis. $\omega$ is the angle within the orbital plane between this line and the major axis, and $\nu$ is the initial orbital phase of the binary relative to the major axis. The BH is set to approach along the $x$-$z$ direction at an angle $\phi$ (relative angle between $v_{\rm rel}$ and $v_{\rm bin}$) and impact parameter $b$. Finally, $\psi$ is the angle of the impact parameter vector within the plane perpendicular to $\mathbf{v}_{\rm rel}$, measured from the $x$-$z$ plane towards the $y$-axis. These angles, along with the other parameters such as mass shown in the diagram, completely specify the initial setup of each simulation run.}
    \label{fig:encountergeometry}
\end{figure}

After determining the intrinsic quantities of the BH and binary, the kinematic parameters of the collision are then chosen, starting with the binary velocity $v_{\rm bin}$ drawn from a Maxwellian distribution. To simplify the analysis, we assume that the BH and binary share the same isotropic distribution, with fiducial values chosen for the bulge and the disk as shown in Table~\ref{tab:params}. Given the value of $v_{\rm bin}$, the relative velocity $v_{\rm rel}$ and the relative angle $\cos \theta$ (with $\theta=0$ being head-on) between $v_{\rm bin}$ and the BH velocity $v_{\rm BH}$ are drawn in succession using their conditional distributions (see Appendix~\ref{secapp:collision}). The BH velocity can be computed directly from these three quantities, and is used in the calculation of the relative angle $\cos\phi = (v_{\rm bin} + v_{\rm BH}\cos\theta)/v_{\rm rel}$ between $v_{\rm bin}$ and $v_{\rm rel}$ (see Fig.~\ref{fig:velocitytriangle}).

\begin{figure*}
    \centering
    \includegraphics[width=0.49\textwidth]{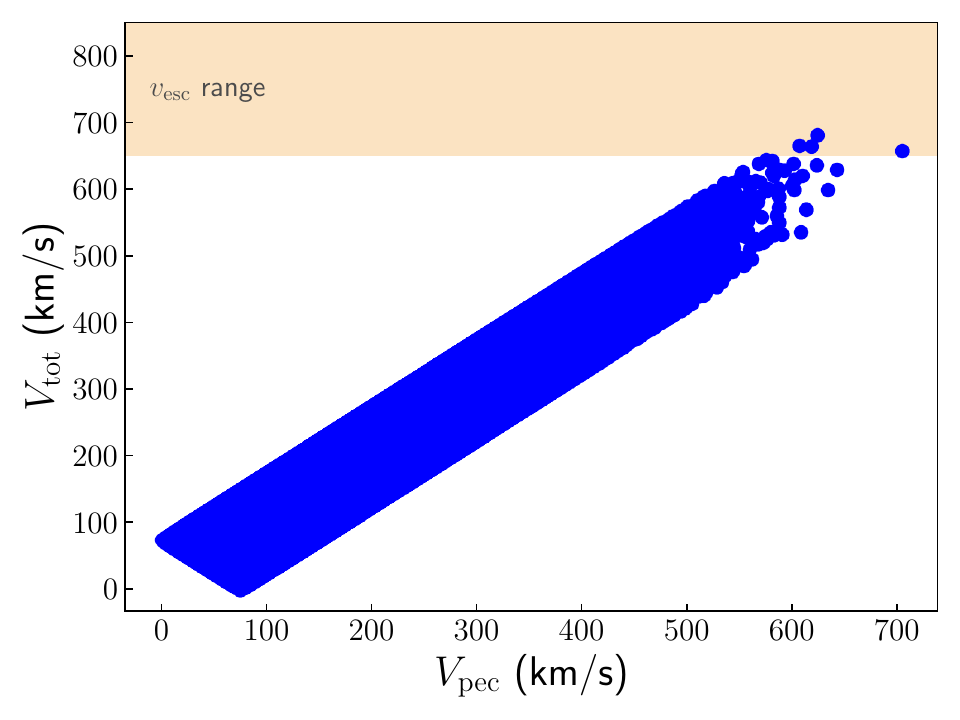}
    \includegraphics[width=0.49\textwidth]{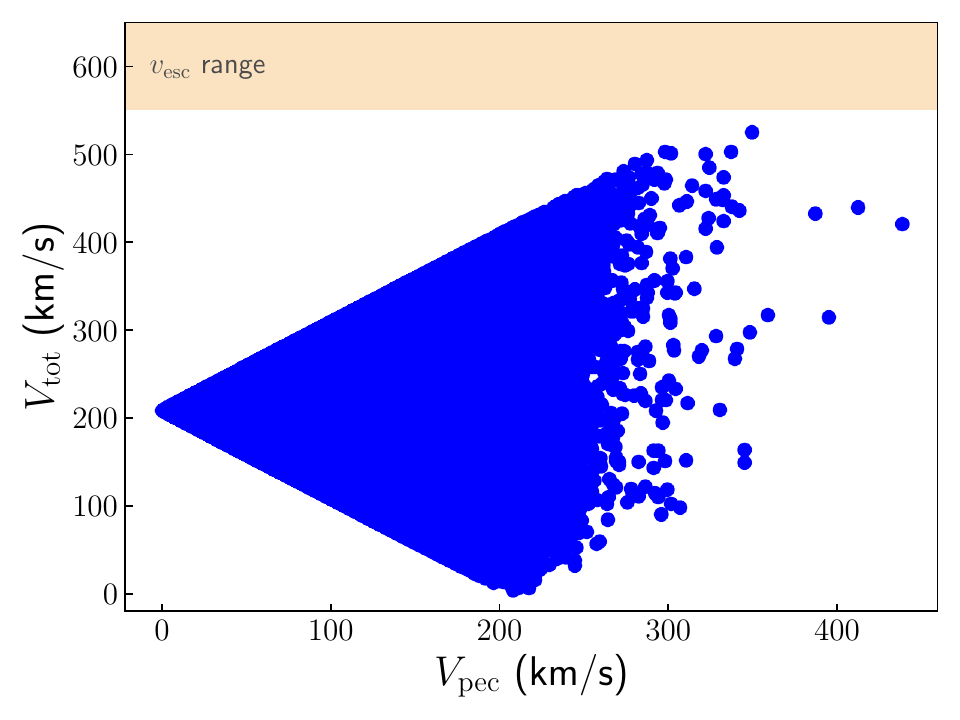}\\
    \includegraphics[width=0.49\textwidth]{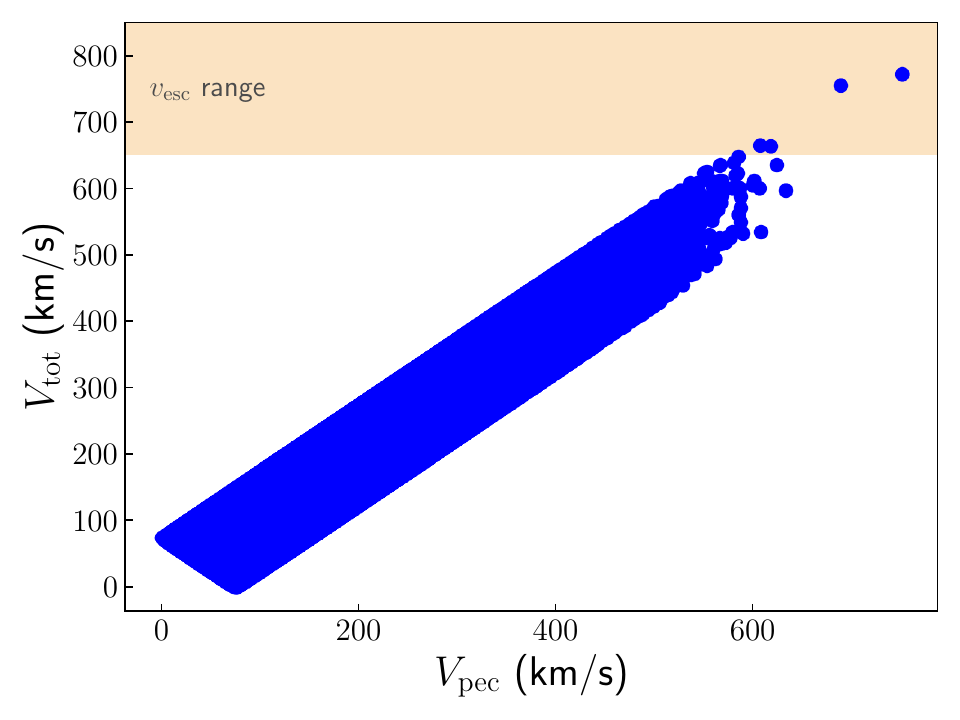}
    \includegraphics[width=0.49\textwidth]{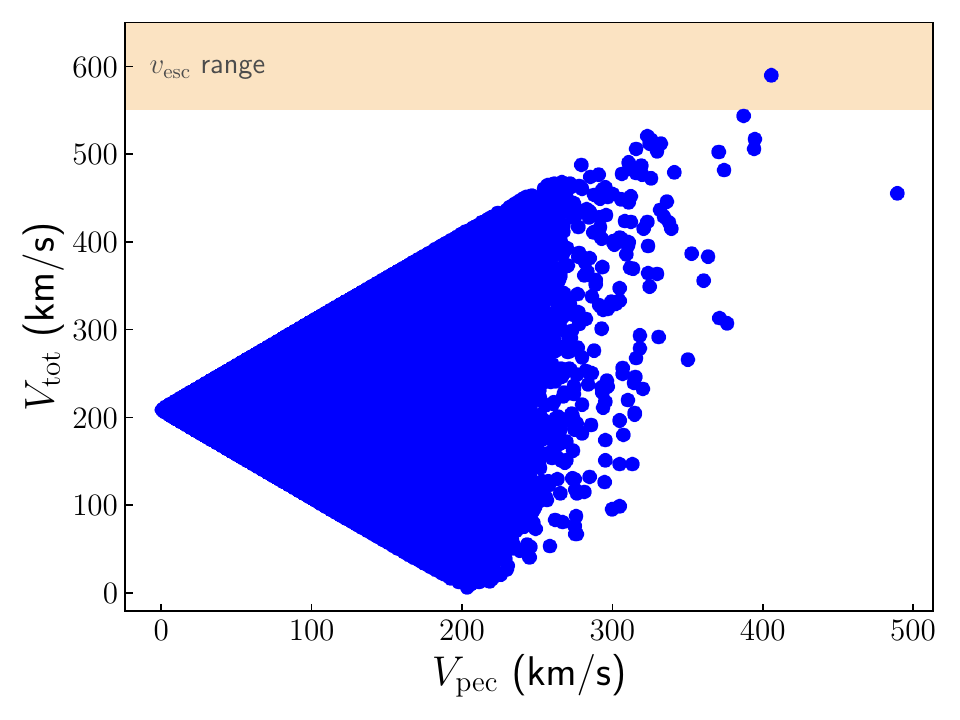}
    \caption{Total velocity $v_{\rm tot}$ plotted against peculiar velocity $v_{\rm pec}$ for ejected primaries (top row) and secondaries (bottom row), in the bulge (left column) and disk (right column). The width of the scatter in each plot corresponds to $v_{\rm rot}$.}
    \label{fig:vtotvpec}
\end{figure*}

Using the binary and BH population statistics presented in the appendices (see Appendices~\ref{secapp:binary} and~\ref{secapp:blackhole}), we can calculate the total encounter rate in the bulge and disk. Given a uniform areal distribution of impact parameters up to an imposed maximum $b_{\rm max}$, an individual BH encounters binary stars within a cylinder of size $\pi b_{\rm max}^2 v_{\rm rel} dt$, so that the total rate is
\begin{equation}
\label{eq:encrate}
\Gamma = \pi b_{\rm max}^2\, \langle v_{\rm rel} \rangle \int n_{\rm BH}\, n_{\rm bin}\, dV = \pi b_{\rm max}^2\, \langle v_{\rm rel} \rangle\, \frac{N_{\rm BH}\, N_{\rm bin}}{M_{*}^2} \int \rho_*^2\, dV~,
\end{equation}
where $\rho_*$ is the stellar density, $M_*$ is the total stellar mass of each component, and $n_{\rm BH}$ and $n_{\rm bin}$ the number density of BH and binary stars. The total BH number is taken to be $N_{\rm BH} = 0.08\,M_{\rm *}/\langle M_{\rm BH} \rangle$ using $\langle M_{\rm BH} \rangle = 20.7~M_\odot$~\citep{2022ApJ...924...56S}, and the binary number $N_{\rm bin} = N_{*}~\langle f_{m} \rangle/(1+\langle f_{m} \rangle)$ is computed using the multiplicity ($f_m$) model of~\citet{2021ApJS..253...32W}. The total number of stars is $N_* = M_*/\langle M \rangle$ with the mean stellar mass derived from the PDMFs of Appendix~\ref{secapp:binary} being $\langle M \rangle = 0.28, 0.33~M_\odot$ for the bulge and disk respectively.  With the total stellar mass $M_{*} = 1.5\times10^{10}, 4.1\times10^{10}~M_\odot$ in the bulge and disk~\citep{2016ARA&A..54..529B},  $N_{\rm BH} = 5.8\times10^{7},1.6\times10^{8}$ and $N_{\rm bin} = 1.1\times10^{10},2.7\times10^{10}$.

\begin{table}
\centering
\caption{Fiducial kinematic and encounter parameters adopted for the bulge and the disk, with the velocity dispersion and rotation velocity from \citet{2008ApJ...688.1060H}, \citet{2012AJ....143...57K}, \citet{2014A&A...562A..66Z}, and \citet{2016ARA&A..54..529B}, and escape velocities from
\citet{2015ApJ...808L..12K, 2024MNRAS.528.5495L, 2017MNRAS.467.1844R, 2024AJ....167..225W,Piffl:2013mla, 2019MNRAS.485.3514D, 2021A&A...649A.136K, 2025ApJ...990..182W,2018A&A...616L...9M}.}
\label{tab:params}
\begin{tabular}{lcc}
\hline
Parameter & Bulge & Disk \\
\hline
$\sigma$ (km/s)         & 110 & 50 \\
$v_{\rm rot}$ (km/s)    & 75  & 210 \\
$v_{\rm esc}$ (km/s)    & 650-850 & 550-650 \\
\hline
\end{tabular}
\end{table}

For the stellar mass density in equation~\eqref{eq:encrate}, we use the exponential density profiles of \citet{2016ARA&A..54..529B} with scale lengths $(h_x, h_y, h_z) = (0.70, 0.44, 0.18)$ kpc for the bulge, and scale length $r_{\rm d} = 2.6$ kpc and scale height $h = 0.3$ kpc for the disk. Integrating over all space for the bulge and over $r > 2$ kpc for the disk, $\int \rho_*^2\, dV = 6.3\times10^{10}~M_\odot^2\,{\rm pc}^{-3}$ for the bulge and $6.7\times10^{9}~M_\odot^2\,{\rm pc}^{-3}$ for the disk. The last ingredient for the encounter rate, Eq.~\eqref{eq:encrate}, is the average relative velocity which can be computed as $\langle v_{\rm rel} \rangle = 4\sigma/\sqrt{\pi} = 248, 113$ km/s for the bulge and disk with their respective velocity dispersions $\sigma$. Taking $b_{\rm max} = 40$ AU as used in the simulations\footnote{Limiting $b$ to this range conservatively underestimates the total ejection rate, although larger impact parameters are unlikely to produce strong scattering events.}, equation~\eqref{eq:encrate} gives $\Gamma \simeq 5\times10^{-3}~{\rm yr}^{-1}$ for the bulge and $2\times10^{-4}~{\rm yr}^{-1}$ for the disk, equivalent to a total of $5\times10^{7}$ and $2\times10^{6}$ encounters respectively within 10 Gyr. These encounter rates then translate the number of ejection events seen in the simulations to estimated ejection rates.

\section{Three-body Simulations}
\label{sec:numerical}

\begin{figure*}
    \centering
    \includegraphics[width=0.49\textwidth]{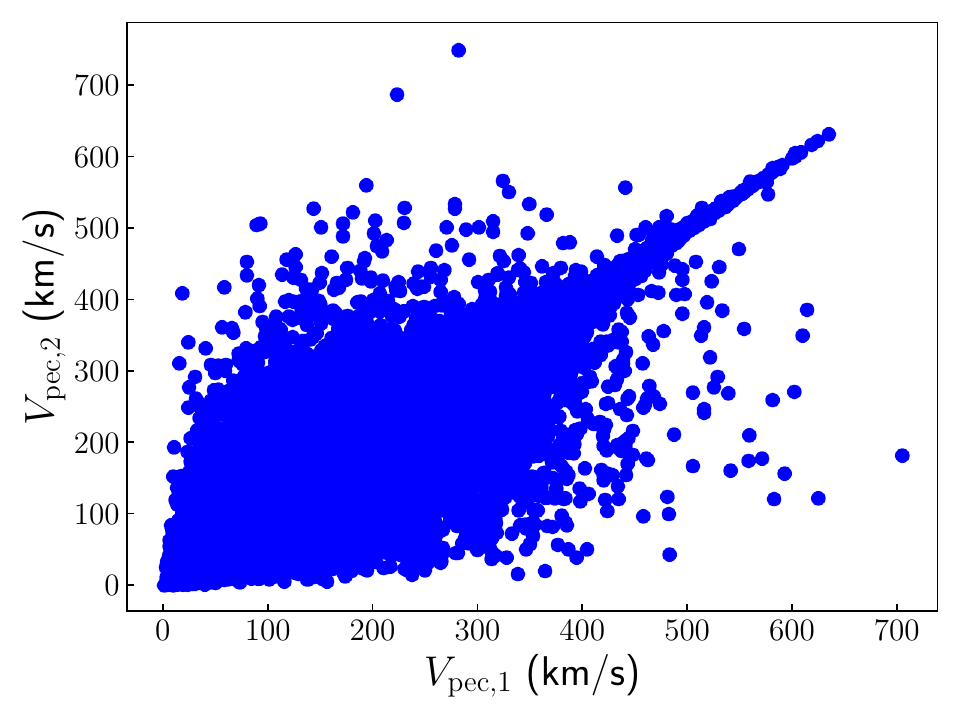}
    \includegraphics[width=0.49\textwidth]{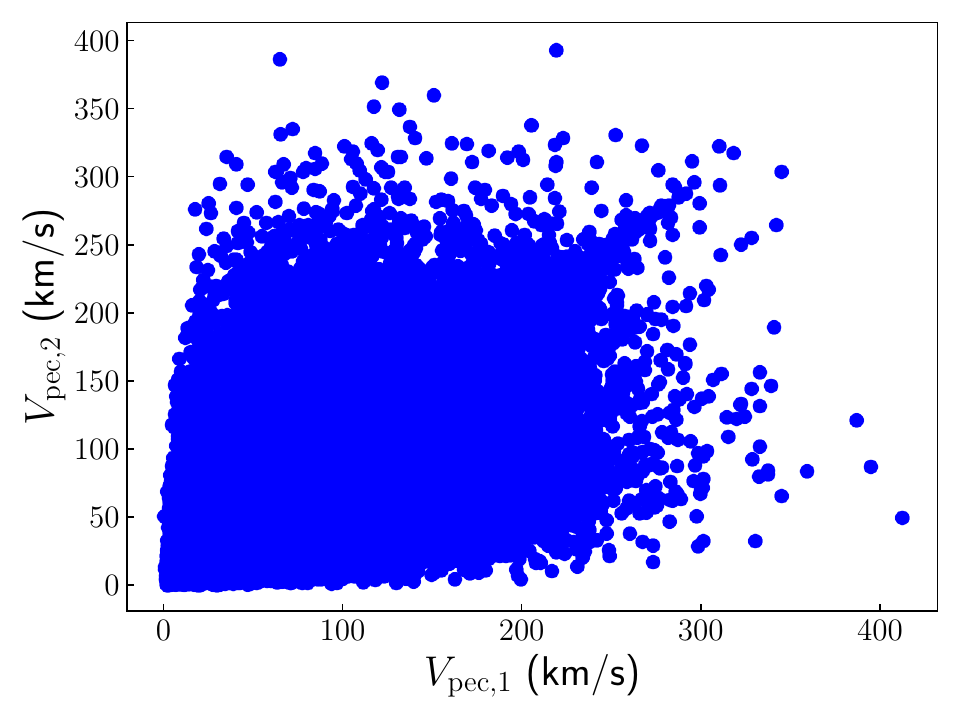}
    \caption{Peculiar velocities of the primary $v_{\rm pec,1}$, and secondary $v_{\rm pec,2}$, of each ionized binary in the bulge (left) and disk (right). Events along the diagonal are the product of weakly bound binaries, whereas events away from the diagonal received large velocity kicks from the close passage of the BH.}
    \label{fig:ionization}
\end{figure*}

We use the $n$-body simulation code \textsc{rebound} \citep{2012A&A...537A.128R} with the high-precision non-symplectic integrator \textsc{ias15} \citep{2015MNRAS.446.1424R}.  This integrator utilizes an adaptive time step with initial time step set to $0.01 \textrm{ yr}$.  With randomly drawn masses, semi-major axis, and eccentricity as explained in Sec.~\ref{sec:scattering} and the Appendices, the center of mass of the binary is initialized at the origin with the $x$-axis along $\mathbf{v}_{\rm bin}$. Next, the specific angles, phases, and parameters of the encounter shown in Fig.~\ref{fig:encountergeometry} are drawn. The initial BH trajectory is set at angle $\phi$ along the upper $x$-$z$ plane at a comfortable initial distance $d_0=\max(40\,b,\, 25a(1+e))$ from the origin, such that the initial gravitational interaction is negligible. The impact parameter is set at an angle $\phi$ from the $z$-axis towards the $-x$-axis, then rotated towards the $y$-axis by a random angle $\psi \in [0,2\pi)$. The orbital plane of the binary is given an isotropic orientation by drawing the inclination $\cos i$ uniformly in $[-1, 1]$, and both the longitude of the ascending node $\Omega$ and the argument of periapsis $\omega$ uniformly in $[0, 2\pi)$. The rotational phase of the stars along their orbit, $\nu$, is computed from the mean anomaly drawn uniformly in $[0,2\pi)$.

Ten million simulations were run for each of the bulge and disk populations, as well as ten million each for the companion BH-single star simulation (see Appendix~\ref{secapp:single}), for a total of forty million simulated encounters. Each individual simulation is integrated until an ejection is identified or the maximum integration time of $20\,d_0/v_{\rm rel}$ is reached. To prevent misidentification with transiently wide orbits, an ejection is registered when any object's separation from the two other objects exceeds $2\,d_0$ on two consecutive checks and confirmed to be unbound to the remaining objects. These other two objects are then checked for boundedness to each other to classify the encounter as an ejection of one (replacement of a binary star with the BH) or both stars (i.e. all objects are unbound), ejection of the BH only (after a period of interactions with the binary), a non-disruptive flyby (the BH leaving within $4.4\,d_0/v_{\rm rel}$ with the binary intact), or a timed-out encounter (possible formation of a semi-stable triple system). For each ejected star, we measure its velocity relative to the initial binary rest frame, corrected to its value at infinity by removing the residual potential energy of the remaining bodies, and adding $\mathbf{v}_{\rm bin}$ vectorially to obtain the peculiar velocity $v_{\rm pec}$. The peculiar velocity is then added to the local rotational velocity (see Table~\ref{tab:params}), whose direction is drawn isotropically relative to the encounter, to obtain    its velocity in the Galactic frame $v_{\rm tot}$.

Physical collisions are not modeled during the integration, with direct contact between the BH and stars assumed to be negligible given the high relative velocities. To prevent the selection of unrealistic binaries whose stellar envelopes overlap, the stellar radii are computed with the formula $R/R_\odot = 0.8\,(M/M_\odot)^{0.7}$ and the eccentricity is redrawn if the sum of the radii is greater than the periapsis separation $a(1-e)$. We also redraw the eccentricity in cases where the primary overfills its Roche lobe at periapsis, $R_1 > R_{L,1}$. For the Roche lobe radius of the primary we use the Eggleton approximation \citep{1983ApJ...268..368E}, with the separation replaced by the periapsis \citep{2024A&A...684A..35B},
\begin{equation}
\label{eq:roche}
    R_{L,1} = a(1-e)\,\frac{0.49q^{-2/3}}{0.6q^{-2/3}+\ln(1+q^{-1/3})}~.
\end{equation}

\section{Results}
\label{sec:results}

From the $10^7$ simulated encounters in the bulge and the disk, about $66\%$ of encounters in the bulge and $52\%$ in the disk were flybys that did not have any significant interaction between the BH and the binary. The higher percentage of flybys in the bulge can be attributed to the higher relative velocity between the BH and binary, which are less easily captured or drawn into a closer trajectory and generally impart less impulse. On the other end of the spectrum, there were a small handful of encounters, 5 in the bulge and 64 in the disk, that timed out. That is, these encounters were evolved for five times the duration of an undisturbed flyby without any ejection, suggesting the formation of a semi-stable hierarchical triple system.

A large fraction of encounters resulted in ionization events in which both the primary and secondary were ejected, amounting to $34\%$ of simulated encounters in the bulge and $48\%$ in the disk. Due to the sizeable relative velocity between the BH and binary coupled with the much larger mass of the BH, the kinetic energy of the BH is usually more than enough to completely disrupt the binary system as long as it passes close enough. Most of these ionizations would presumably involve only a short but strong interaction period, and only some would involve an intermediary triple system.

\begin{figure*}
    \centering
    \includegraphics[width=0.49\textwidth]{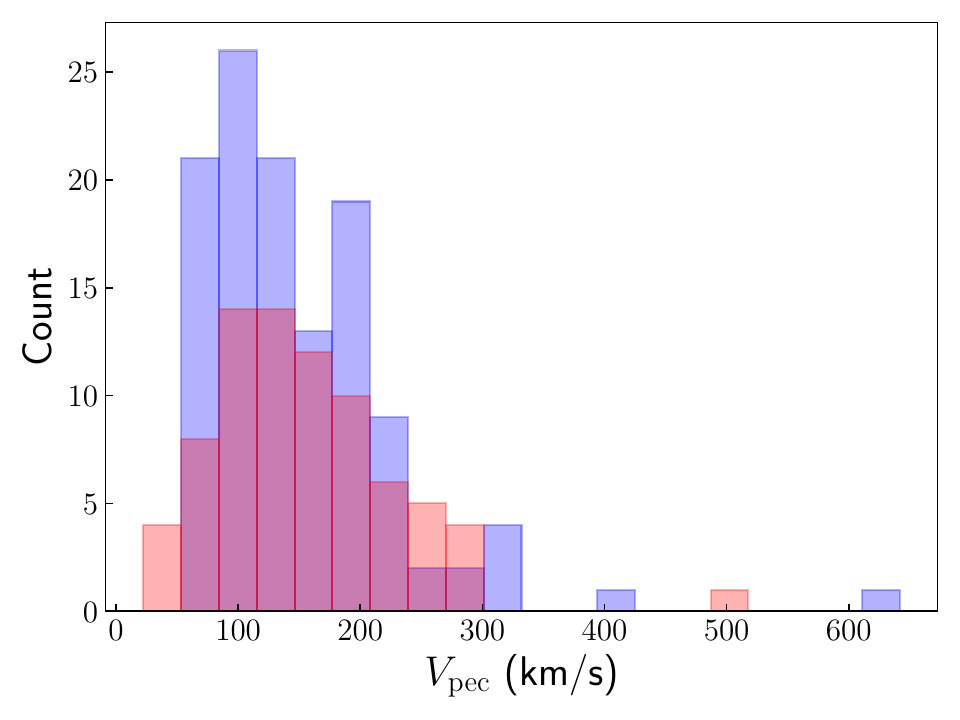}
    \includegraphics[width=0.49\textwidth]{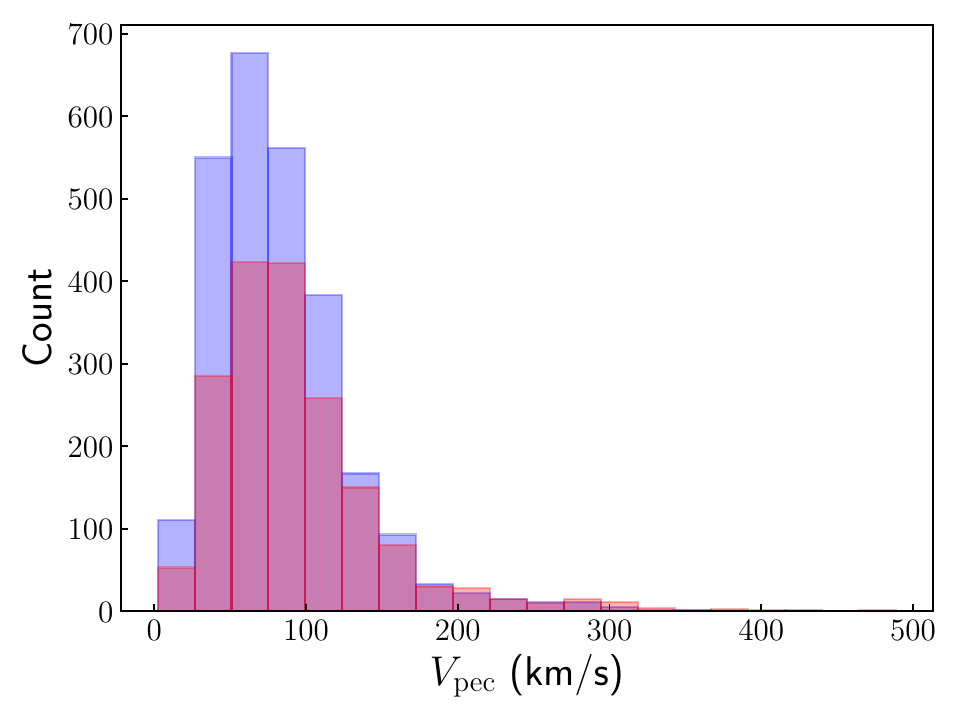}
    \caption{Peculiar velocity of the ejected star in exchange interactions, where ejected primaries are shown in blue and ejected secondaries in red. The left panel shows the bulge statistics (197 exchanges) and the right panel shows the disk statistics (4436 exchanges) from 10 million total encounters each.}
    \label{fig:exchange}
\end{figure*}

In our simulations, only a very small fraction of encounters resulted in an exchange event, where the BH replaced either the primary or secondary star. Compared to the bulge with 197 exchange encounters (119 primary ejections and 78 secondary), the disk had a much higher exchange rate with 4436 (2644 primary and 1792 secondary) encounters. This difference can be attributed to the slower $v_{\rm rel}$ from the lower velocity dispersion in the disk, which allows more BH-binary trajectories to be bound. Not only were exchange interactions more frequent in the disk, but these exchanges were also responsible for the highest peculiar velocity events in the disk. As seen in Fig.~\ref{fig:vpeca}, the largest peculiar velocities in the disk come from tightly bound binaries, highlighting the importance of three-body dynamics. On the other hand, the highest velocity stars in the bulge come from ionization events, where the BH disrupts the binary and effectively scatters with an individual star.  The binary itself plays a minor role in such interactions, with the orbital velocity of the binary perhaps adding $\pm \mathcal{O}(10) ~\textrm{km/s}$ to $v_{\rm rel}$ and $v_{\rm pec}$. Therefore as shown in Fig.~\ref{fig:vpeca}, many of the highest peculiar velocity events in the bulge come from widely separated binaries. These scattering statistics can be compared to the companion BH-single star scattering simulation described in Appendix~\ref{secapp:single}, which produced results similar to the bulge simulation.

\begin{figure*}
    \centering
    \includegraphics[width=0.49\textwidth]{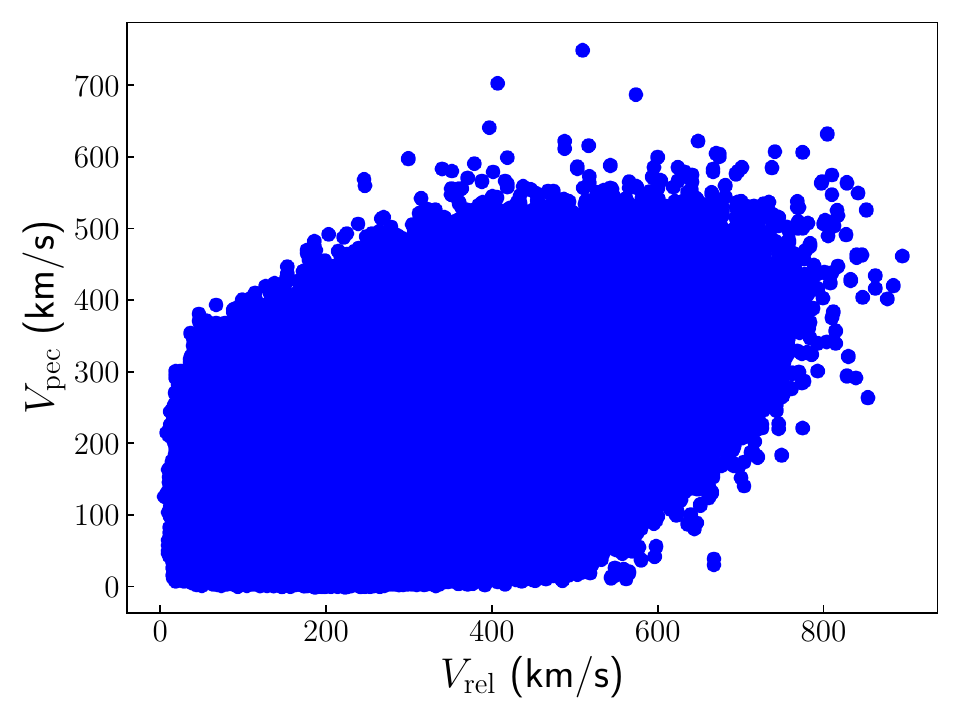}
    \includegraphics[width=0.49\textwidth]{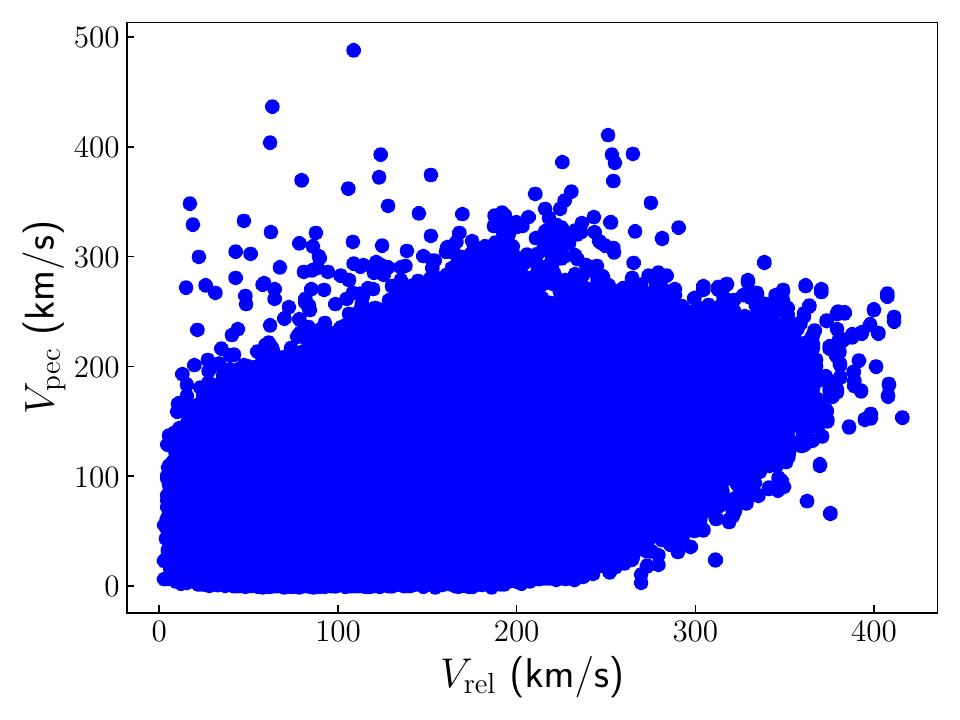}
    \caption{Peculiar velocity of ejected stars against the initial relative velocity $v_{\rm rel}$ of each encounter, in the bulge (left) and disk (right). The fastest ejected stars in the bulge come from moderately high relative velocity encounters, whereas the disk favors relatively slow moving encounters, reflecting their different ejection channels.}
    \label{fig:vpecvrel}
\end{figure*}

\begin{figure*}
    \centering
    \includegraphics[width=0.49\textwidth]{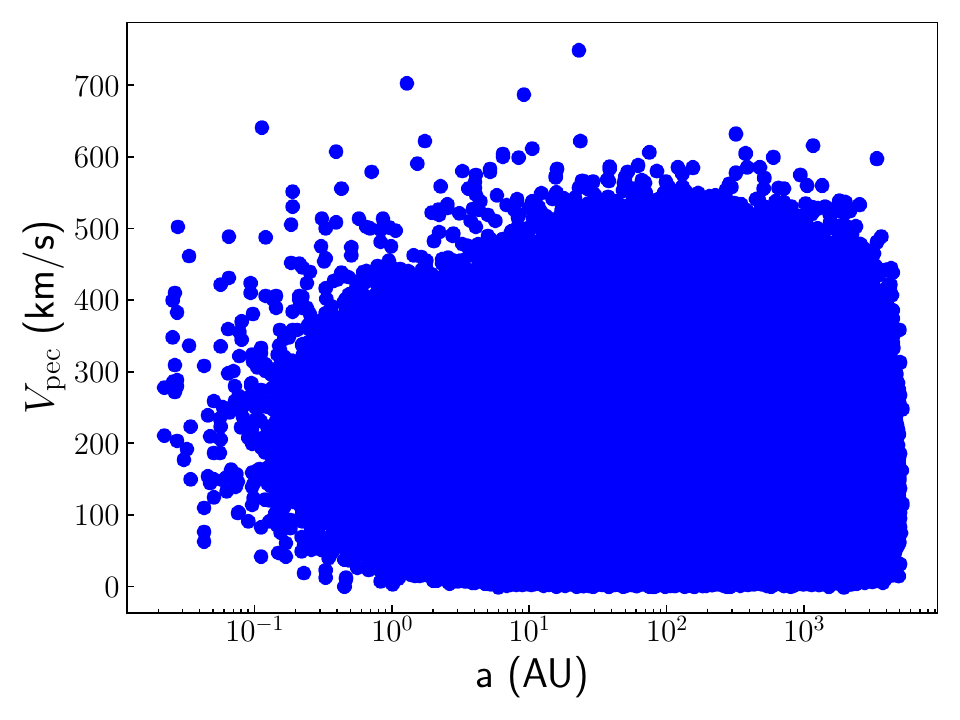}
    \includegraphics[width=0.49\textwidth]{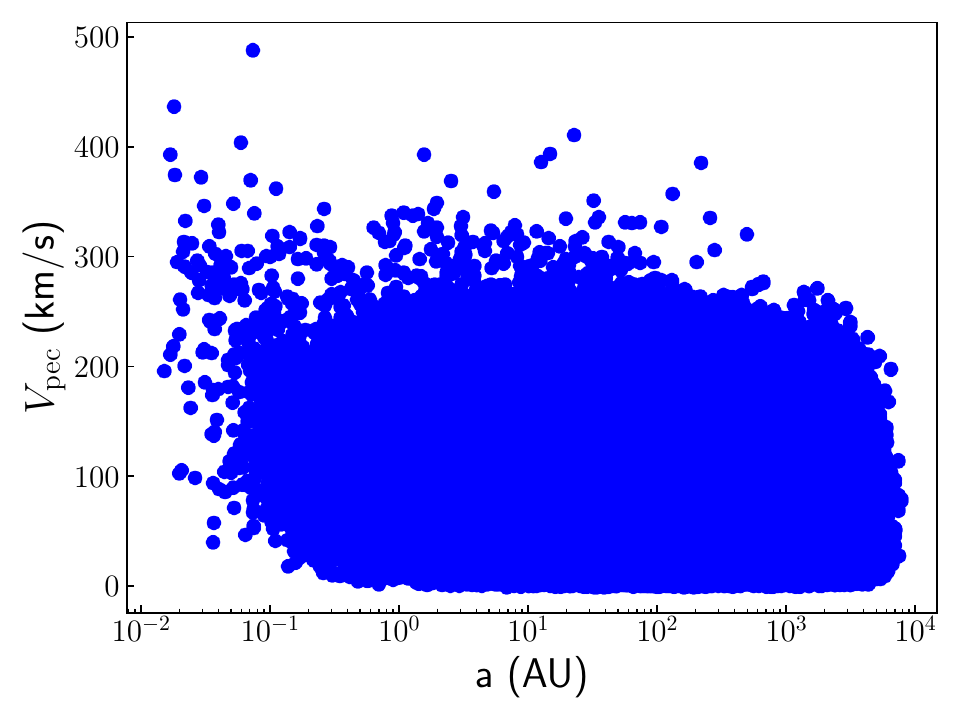}
    \caption{Peculiar velocity of ejected stars against the semi-major axis $a$ of the binary, in the bulge (left) and disk (right). The high-velocity stars in the disk originate mostly from tight binaries, highlighting the importance of the binary.}
    \label{fig:vpeca}
\end{figure*}

However, the role of exchange interactions is not straightforward, with Fig.~\ref{fig:exchange} showing a complicated picture. While the disk shows significantly more exchanges, the bulge has a few outlier events, including one with $v_{\rm pec}$ exceeding $600$ km/s. Although captures are much rarer in the bulge, the large $v_{\rm rel}$ in these outlier events results in high ejection velocity. Further differences between disk scattering and bulge scattering can be found in Fig.~\ref{fig:vpecvrel}. In the left panel displaying bulge events, high peculiar velocity stars usually have high $v_{\rm rel}$ to begin with. For the disk events in the right panel, some ejected stars with high $v_{\rm pec}$ and $v_{\rm rel}$ do exist in the upper right portion of the graph. However, an additional population of the highest peculiar velocity stars in the disk comes from low $v_{\rm rel}$ configurations, which implies that these stars derive their kinetic energy from the binary. Once again, this corresponds to the different scattering channels for high velocity stars which dominate in the bulge and disk.

\begin{figure*}
    \centering
    \includegraphics[width=0.49\textwidth]{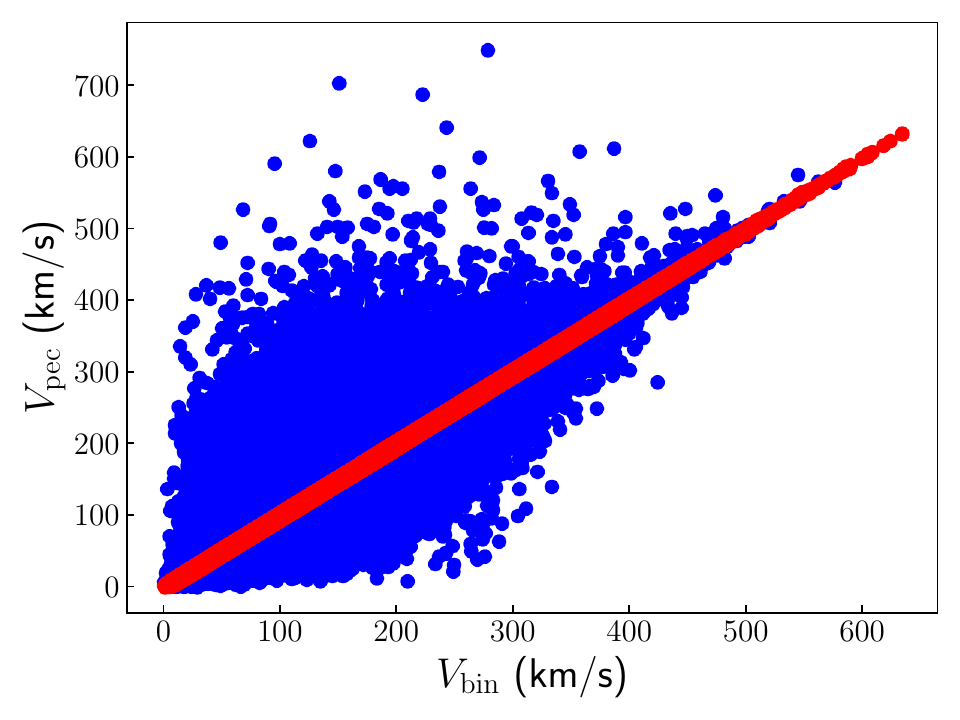}
    \includegraphics[width=0.49\textwidth]{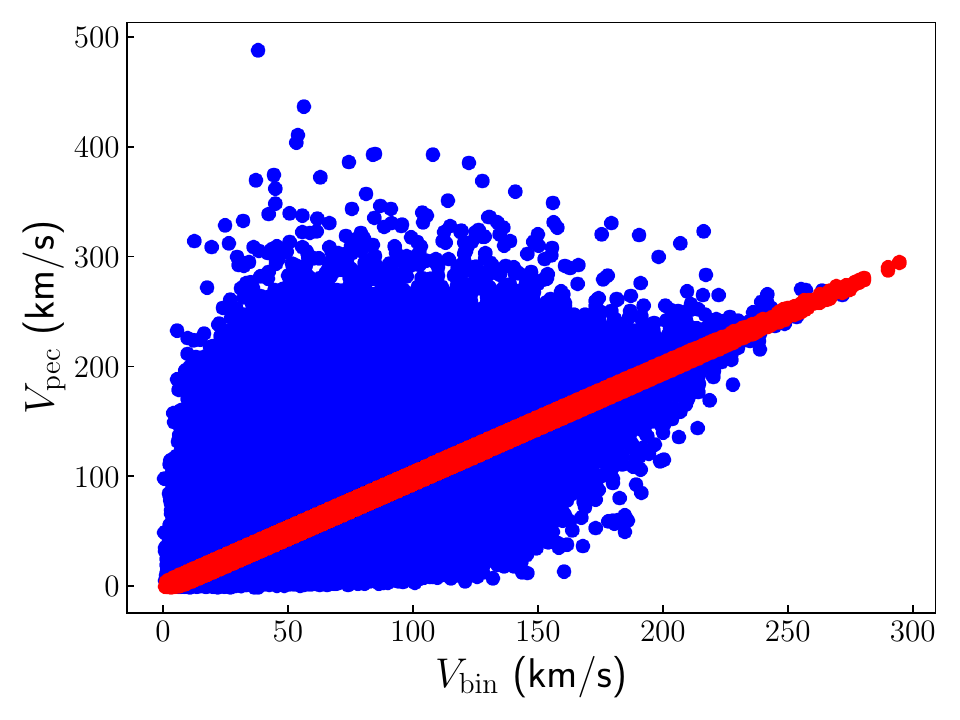}
    \caption{Peculiar velocity $v_{\rm pec}$ of ejected stars against the velocity $v_{\rm bin}$ of their binary before the encounter, in the bulge (left) and disk (right). Red points are stars whose speed changed by less than $5$ km/s, which were merely separated from their companion without being significantly kicked. On the other hand, the blue points received a significant kick and are ejections we attribute to BH-binary scattering.}
    \label{fig:vpecvbin}
\end{figure*}

For ionization events, Fig.~\ref{fig:ionization} shows a diagonal line in the $v_{\rm pec,2}$-$v_{\rm pec,1}$ plane that is especially prominent in the bulge. These ionization events can be attributed to wide binaries with low orbital velocity and small binding energy, so that even a small perturbation from a passing BH ionizes the binary and ejects two stars with nearly the same peculiar velocities. Some of the highest peculiar velocity stars are produced in this manner, where the initial binary already had large velocity $v_{\rm bin}$ in the tail of the Maxwellian distribution. Therefore, we can exclude ejected stars which have not received a significant kick from the BH. In Fig.~\ref{fig:vpecvbin}, the peculiar velocity of each star is compared with the binary velocity before scattering (similarly $v_{\rm star}$ is compared for BH-single star scattering). Ejected stars along the diagonal with $v_{\rm pec}$ within $5$ km/s of $v_{\rm bin}$ are marked in red, and include some of the candidate runaway stars. Since these possible runaway stars originate from binaries that may already exceed the escape velocity, it is inappropriate to attribute these possible runaway stars to the BH-binary scattering mechanism.

Finally, Fig.~\ref{fig:vtotvpec} shows $v_{\rm tot}$-$v_{\rm pec}$ for primary and secondary stars in the bulge and the disk. Since the velocity dispersion was taken to be isotropic, there is no preferred axis in the Galactic frame and therefore the rotation velocity $v_{\rm rot}$ and peculiar velocity $v_{\rm pec}$ have random relative orientation. The shape of the scatter seen in the bulge (rectangle) and disk (cone) is just due to the random vector addition of the rotation velocity, which is significantly larger in the disk than in the bulge. The small scatter of the bulge results in the highest $v_{\rm pec}$ stars typically having the highest $v_{\rm tot}$, whereas in the disk, the larger scatter favors slightly lower $v_{\rm pec}$ stars which are more abundant and stochastically align with $v_{\rm rot}$. While there is no significant difference between primaries and secondaries in the bulge, secondaries are ejected at higher velocities in the disk from the dominant exchange channel due to their lower mass.

We can now estimate the total rate of runaway and high velocity stars produced by this scattering mechanism by comparing the distribution of generated high velocity events to the escape velocity. Since the value of the escape velocity depends both on the radial distance from the Galactic center and also varies with the Galactic model, we take a range of values in the disk and the bulge. For the disk, estimates range from $\sim500$-$580$ km/s at the solar radius \citep{Piffl:2013mla,2018A&A...616L...9M,2019MNRAS.485.3514D,2021A&A...649A.136K,2025ApJ...990..182W} to $\sim570$-$650$ km/s near $5$ kpc \citep{2018A&A...616L...9M,2025ApJ...990..182W}, from which we take the range to be $550$-$650$ km/s to reflect the concentration of stars closer to the center where most of the scattering events would occur. For the bulge, we take the range to be from $\sim 650$ km/s at the edge of the bulge \citep{2015ApJ...808L..12K,2024MNRAS.528.5495L} to $850$ km/s \citep{2017MNRAS.467.1844R,2024MNRAS.528.5495L,2024AJ....167..225W} near the center.

Since none of the stars in either the binary or single star (see Appendix~\ref{secapp:single}) simulations exceed the maximum escape velocity threshold, the efficiency of this mechanism for producing runaway stars depends on the Galactic model and radius at ejection. Therefore, we calculate the rate of possible runaway stars by considering the simulation events produced within the possible escape range, filtering out stars that received less than a $5$ km/s kick as discussed above. Given the total encounter rate of equation~\eqref{eq:encrate}, the one remaining simulated star with ejection velocity above $550$ km/s for the disk results in a rate of approximately $\sim 0.2$ possible runaway stars per 10 Gyr. For the bulge, the estimated rate is $\sim20$ possible runaway stars per 10 Gyr, which is significantly higher than the disk due to the larger encounter rate as well as having more high velocity events. These can be compared to the BH-single star scattering considered in Appendix~\ref{secapp:single}, whose rates work out to be $\sim40$ and $\sim1$ possible runaway stars per 10 Gyr for the bulge and disk respectively. Due to the small-number statistics compounded with modeling uncertainties in the simulation, these rates are taken as order of magnitude estimates.

Observationally, the production rate of unbound late-type stars is poorly constrained largely due to their faintness. Candidate hypervelocity stars of spectral types G and K from the SDSS catalog~\citep{2014ApJ...780....7P} were found to be bound to the Galaxy once their kinematics were revisited \citep{2015A&A...576L..14Z}, and a search of Gaia DR3 found no hypervelocity star candidates faster than $700$ km/s with robust kinematics \citep{2022MNRAS.515..767M}. We therefore compare the production rate computed above with that of the Hills mechanism, for which recent estimates and limits span $10^{-5}$-$10^{-4}~{\rm yr}^{-1}$ \citep{annurev:/content/journals/10.1146/annurev-astro-082214-122230,2022MNRAS.515..767M,Verberne:2024fag}, or $10^5$-$10^6$ unbound stars per 10 Gyr. The total rate from BH-binary and BH-single star scattering in both the bulge and disk is about $\sim 60$ per 10 Gyr or $\sim 6\times10^{-9}~{\rm yr}^{-1}$, roughly four orders of magnitude lower than the Hills mechanism.

\section{Conclusions}
\label{sec:conclusions}

In this paper, we explored the efficiency of BH-binary star scattering in generating runaway stars from the Milky Way by generating 10 million simulated encounters each in the Galactic bulge and the disk. In order to distinguish the role of the binary, 10 million simulations of BH-single star encounters for each component were also generated and their statistics compared. The numerical simulation is based on several models in the literature, which provide the distributions for the black hole mass and various binary parameters such as stellar multiplicity, primary mass and mass ratio, period, and eccentricity. These parameters along with the kinematic parameters that determine the orientation and velocity of the BH are stochastically drawn for each simulation, which fully specify the scattering event. For each ejected object, the ejection velocity (with respect to the binary COM) is then combined with the binary velocity and rotation velocity to produce the total velocity.

The bulge and the disk were shown to be dominated by different scattering channels. Due to the high relative velocity between objects in the bulge, captures were less efficient. Accordingly, most of the high velocity stars originated from ionization events in which both stars were ejected, including pseudo-single star BH scattering where the BH passed nearby and strongly kicked one of the binary stars. On the other hand, exchange events where the BH replaces one of the binary stars while capturing the other were more efficient in the disk. Consequently, many of the high velocity ejected stars were ejected from tight binaries with deep gravitational potentials.

Finally, we computed the approximate rate of runaway star production from this mechanism.  Due to uncertainties in the escape velocities for the bulge and disk, we take a range of $650-850$ km/s and $550-650$ km/s respectively. After excluding stars which gained negligible velocity from the encounter, the total estimated rates of ejected stars from BH-binary scattering that lie in the runaway range are $2\times10^{-9}$ and $2\times10^{-11}$ per year in the bulge and disk respectively. These are less than but comparable to the rates found in our BH-single star simulations, which are $4\times10^{-9} \textrm{ yr}^{-1}$ in the bulge and $10^{-10} \textrm{ yr}^{-1}$ in the disk. Although these rates are orders of magnitude lower than the estimated rate from the Hills mechanism, this mechanism could have produced a few runaway stars over the 10 Gyr history of the Milky Way. In contrast to the Hills mechanism and other studied processes, the BH scattering mechanism studied in this work produces mainly late-type runaway stars. A distinctive signature of this mechanism would therefore be a sub-solar-mass star moving close to the local escape velocity whose trajectory traces back neither to the Galactic center nor to a supernova remnant.

\section*{Acknowledgements}
\addcontentsline{toc}{section}{Acknowledgments}
The author thanks Anna C. Childs for extensive discussions and a basic version of the simulation code. The manuscript and numerical simulation were prepared with the assistance of Claude AI~\citep{Claude2026}.

\section*{Data Availability}
The data and code underlying this article will be shared on reasonable request to the author.

\bibliographystyle{mnras}
\bibliography{hypervelocity} 

@ARTICLE{2021ApJS..253...32W,
       author = {{Wells}, Mark A. and {Pr{\v{s}}a}, Andrej},
        title = "{Building and Calibrating the Binary Star Population Using Kepler Data}",
      journal = {\apjs},
         year = 2021,
        month = mar,
       volume = {253},
       number = {1},
          eid = {32},
        pages = {32},
          doi = {10.3847/1538-4365/abd5ba},
archivePrefix = {arXiv},
       eprint = {2012.14673},
 primaryClass = {astro-ph.SR},
       adsurl = {https://ui.adsabs.harvard.edu/abs/2021ApJS..253...32W}
}

@ARTICLE{2017ApJS..230...15M,
       author = {{Moe}, Maxwell and {Di Stefano}, Rosanne},
        title = "{Mind Your Ps and Qs: The Interrelation between Period (P) and Mass-ratio (Q) Distributions of Binary Stars}",
      journal = {\apjs},
         year = 2017,
        month = jun,
       volume = {230},
       number = {2},
          eid = {15},
        pages = {15},
          doi = {10.3847/1538-4365/aa6fb6},
archivePrefix = {arXiv},
       eprint = {1606.05347},
 primaryClass = {astro-ph.SR},
       adsurl = {https://ui.adsabs.harvard.edu/abs/2017ApJS..230...15M}
}

@ARTICLE{2016ARA&A..54..529B,
       author = {{Bland-Hawthorn}, Joss and {Gerhard}, Ortwin},
        title = "{The Galaxy in Context: Structural, Kinematic, and Integrated Properties}",
      journal = {\araa},
         year = 2016,
        month = sep,
       volume = {54},
        pages = {529-596},
          doi = {10.1146/annurev-astro-081915-023441},
archivePrefix = {arXiv},
       eprint = {1602.07702},
 primaryClass = {astro-ph.GA},
       adsurl = {https://ui.adsabs.harvard.edu/abs/2016ARA&A..54..529B}
}

@ARTICLE{2003PASP..115..763C,
       author = {{Chabrier}, Gilles},
        title = "{Galactic Stellar and Substellar Initial Mass Function}",
      journal = {\pasp},
         year = 2003,
        month = jul,
       volume = {115},
       number = {809},
        pages = {763-795},
          doi = {10.1086/376392},
archivePrefix = {arXiv},
       eprint = {astro-ph/0304382},
 primaryClass = {astro-ph},
       adsurl = {https://ui.adsabs.harvard.edu/abs/2003PASP..115..763C}
}

@ARTICLE{2017MNRAS.470.1360B,
       author = {{Bovy}, Jo},
        title = "{Stellar inventory of the solar neighbourhood using Gaia DR1}",
      journal = {\mnras},
         year = 2017,
        month = sep,
       volume = {470},
       number = {2},
        pages = {1360-1387},
          doi = {10.1093/mnras/stx1277},
archivePrefix = {arXiv},
       eprint = {1704.05063},
 primaryClass = {astro-ph.GA},
       adsurl = {https://ui.adsabs.harvard.edu/abs/2017MNRAS.470.1360B}
}

@ARTICLE{2001ApJ...554.1274C,
       author = {{Chabrier}, Gilles},
        title = "{The Galactic Disk Mass Budget. I. Stellar Mass Function and Density}",
      journal = {\apj},
         year = 2001,
        month = jun,
       volume = {554},
       number = {2},
        pages = {1274-1281},
          doi = {10.1086/321401},
archivePrefix = {arXiv},
       eprint = {astro-ph/0107018},
 primaryClass = {astro-ph},
       adsurl = {https://ui.adsabs.harvard.edu/abs/2001ApJ...554.1274C}
}

@ARTICLE{2018MNRAS.473.1186E,
       author = {{Elbert}, Oliver D. and {Bullock}, James S. and {Kaplinghat}, Manoj},
        title = "{Counting black holes: The cosmic stellar remnant population and implications for LIGO}",
      journal = {\mnras},
         year = 2018,
        month = jan,
       volume = {473},
       number = {1},
        pages = {1186-1194},
          doi = {10.1093/mnras/stx1959},
archivePrefix = {arXiv},
       eprint = {1703.02551},
 primaryClass = {astro-ph.GA},
       adsurl = {https://ui.adsabs.harvard.edu/abs/2018MNRAS.473.1186E}
}

@ARTICLE{2021ApJ...911L..23C,
       author = {{Chiti}, Anirudh and {Mardini}, Mohammad K. and {Frebel}, Anna and {Daniel}, Tatsuya},
        title = "{The Metal-poor Metallicity Distribution of the Ancient Milky Way}",
      journal = {\apjl},
         year = 2021,
        month = apr,
       volume = {911},
       number = {2},
          eid = {L23},
        pages = {L23},
          doi = {10.3847/2041-8213/abd629},
archivePrefix = {arXiv},
       eprint = {2103.16642},
 primaryClass = {astro-ph.GA},
       adsurl = {https://ui.adsabs.harvard.edu/abs/2021ApJ...911L..23C}
}

@ARTICLE{1955ApJ...121..161S,
       author = {{Salpeter}, Edwin E.},
        title = "{The Luminosity Function and Stellar Evolution.}",
      journal = {\apj},
         year = 1955,
        month = jan,
       volume = {121},
        pages = {161},
          doi = {10.1086/145971},
       adsurl = {https://ui.adsabs.harvard.edu/abs/1955ApJ...121..161S}
}

@ARTICLE{2022ApJ...924...56S,
       author = {{Sicilia}, Alex and {Lapi}, Andrea and {Boco}, Lumen and {Spera}, Mario and {Di Carlo}, Ugo N. and {Mapelli}, Michela and {Shankar}, Francesco and {Alexander}, David M. and {Bressan}, Alessandro and {Danese}, Luigi},
        title = "{The Black Hole Mass Function Across Cosmic Times. I. Stellar Black Holes and Light Seed Distribution}",
      journal = {\apj},
         year = 2022,
        month = jan,
       volume = {924},
       number = {2},
          eid = {56},
        pages = {56},
          doi = {10.3847/1538-4357/ac34fb},
archivePrefix = {arXiv},
       eprint = {2110.15607},
 primaryClass = {astro-ph.GA},
       adsurl = {https://ui.adsabs.harvard.edu/abs/2022ApJ...924...56S}
}

@article{Piffl:2013mla,
    author = "Piffl, Til and others",
    title = "{The RAVE survey: the Galactic escape speed and the mass of the Milky Way}",
    eprint = "1309.4293",
    archivePrefix = "arXiv",
    primaryClass = "astro-ph.GA",
    doi = "10.1051/0004-6361/201322531",
    journal = {\aap},
    volume = "562",
    pages = "A91",
    year = "2014"
}

@ARTICLE{2023AJ....166...12L,
       author = {{Li}, Qing-Zheng and {Huang}, Yang and {Dong}, Xiao-Bo and {Zhang}, Hua-Wei and {Beers}, Timothy C. and {Yuan}, Zhen},
        title = "{On the Origins of Extreme Velocity Stars as Revealed by Large-scale Galactic Surveys}",
      journal = {\aj},
         year = 2023,
        month = jul,
       volume = {166},
       number = {1},
          eid = {12},
        pages = {12},
          doi = {10.3847/1538-3881/acd1dc},
archivePrefix = {arXiv},
       eprint = {2207.04406},
 primaryClass = {astro-ph.GA},
       adsurl = {https://ui.adsabs.harvard.edu/abs/2023AJ....166...12L}
}

@ARTICLE{2023ApJ...953...19C,
       author = {{Cabrera}, Tom{\'a}s and {Rodriguez}, Carl L.},
        title = "{Runaway and Hypervelocity Stars from Compact Object Encounters in Globular Clusters}",
      journal = {\apj},
         year = 2023,
        month = aug,
       volume = {953},
       number = {1},
          eid = {19},
        pages = {19},
          doi = {10.3847/1538-4357/acdc22},
archivePrefix = {arXiv},
       eprint = {2302.03048},
 primaryClass = {astro-ph.GA},
       adsurl = {https://ui.adsabs.harvard.edu/abs/2023ApJ...953...19C}
}

@ARTICLE{2023ApJ...946..104W,
       author = {{Weatherford}, Newlin C. and {K{\i}ro{\u{g}}lu}, Fulya and {Fragione}, Giacomo and {Chatterjee}, Sourav and {Kremer}, Kyle and {Rasio}, Frederic A.},
        title = "{Stellar Escape from Globular Clusters. I. Escape Mechanisms and Properties at Ejection}",
      journal = {\apj},
         year = 2023,
        month = apr,
       volume = {946},
       number = {2},
          eid = {104},
        pages = {104},
          doi = {10.3847/1538-4357/acbcc1},
archivePrefix = {arXiv},
       eprint = {2211.16523},
 primaryClass = {astro-ph.GA},
       adsurl = {https://ui.adsabs.harvard.edu/abs/2023ApJ...946..104W}
}

@ARTICLE{1988Natur.331..687H,
       author = {{Hills}, J.~G.},
        title = "{Hyper-velocity and tidal stars from binaries disrupted by a massive Galactic black hole}",
      journal = {\nat},
         year = 1988,
        month = feb,
       volume = {331},
       number = {6158},
        pages = {687-689},
          doi = {10.1038/331687a0},
       adsurl = {https://ui.adsabs.harvard.edu/abs/1988Natur.331..687H}
}

@article{S5:2019vnd,
    author = "Koposov, Sergey E. and others",
    collaboration = "S5",
    title = "{Discovery of a nearby 1700~km~s$^{-1}$ star ejected from the Milky Way by Sgr~A*}",
    eprint = "1907.11725",
    archivePrefix = "arXiv",
    doi = "10.1093/mnras/stz3081",
    journal = {\mnras},
    volume = "491",
    number = "2",
    pages = "2465--2480",
    year = "2020"
}

@ARTICLE{Brown_2005,
       author = {{Brown}, Warren R. and {Geller}, Margaret J. and {Kenyon}, Scott J. and {Kurtz}, Michael J.},
        title = "{Discovery of an Unbound Hypervelocity Star in the Milky Way Halo}",
      journal = {\apjl},
         year = 2005,
        month = feb,
       volume = {622},
       number = {1},
        pages = {L33},
          doi = {10.1086/429378}
}

@ARTICLE{2022MNRAS.515..767M,
       author = {{Marchetti}, Tommaso and {Evans}, Fraser A. and {Rossi}, Elena Maria},
        title = "{Gaia DR3 in 6D: the search for fast hypervelocity stars and constraints on the galactic centre environment}",
      journal = {\mnras},
         year = 2022,
        month = sep,
       volume = {515},
       number = {1},
        pages = {767-774},
          doi = {10.1093/mnras/stac1777},
archivePrefix = {arXiv},
       eprint = {2206.06962},
 primaryClass = {astro-ph.GA},
       adsurl = {https://ui.adsabs.harvard.edu/abs/2022MNRAS.515..767M}
}

@ARTICLE{2024A&A...685A.162S,
       author = {{Scholz}, R.-D.},
        title = "{Hypervelocity star candidates from Gaia DR2 and DR3 proper motions and parallaxes}",
      journal = {\aap},
         year = 2024,
        month = may,
       volume = {685},
          eid = {A162},
        pages = {A162},
          doi = {10.1051/0004-6361/202348430},
archivePrefix = {arXiv},
       eprint = {2402.10714},
 primaryClass = {astro-ph.GA},
       adsurl = {https://ui.adsabs.harvard.edu/abs/2024A&A...685A.162S}
}

@ARTICLE{2014ApJ...787...89B,
       author = {{Brown}, Warren R. and {Geller}, Margaret J. and {Kenyon}, Scott J.},
        title = "{MMT Hypervelocity Star Survey. III. The Complete Survey}",
      journal = {\apj},
         year = 2014,
        month = may,
       volume = {787},
       number = {1},
          eid = {89},
        pages = {89},
          doi = {10.1088/0004-637X/787/1/89},
archivePrefix = {arXiv},
       eprint = {1401.7342},
 primaryClass = {astro-ph.SR},
       adsurl = {https://ui.adsabs.harvard.edu/abs/2014ApJ...787...89B}
}

@ARTICLE{2018ApJ...865...15S,
       author = {{Shen}, Ken J. and {Boubert}, Douglas and {G{\"a}nsicke}, Boris T. and {Jha}, Saurabh W. and {Andrews}, Jennifer E. and {Chomiuk}, Laura and {Foley}, Ryan J. and {Fraser}, Morgan and {Gromadzki}, Mariusz and {Guillochon}, James and {Kotze}, Marissa M. and {Maguire}, Kate and {Siebert}, Matthew R. and {Smith}, Nathan and {Strader}, Jay and {Badenes}, Carles and {Kerzendorf}, Wolfgang E. and {Koester}, Detlev and {Kromer}, Markus and {Miles}, Broxton and {Pakmor}, R{\"u}diger and {Schwab}, Josiah and {Toloza}, Odette and {Toonen}, Silvia and {Townsley}, Dean M. and {Williams}, Brian J.},
        title = "{Three Hypervelocity White Dwarfs in Gaia DR2: Evidence for Dynamically Driven Double-degenerate Double-detonation Type Ia Supernovae}",
      journal = {\apj},
         year = 2018,
        month = sep,
       volume = {865},
       number = {1},
          eid = {15},
        pages = {15},
          doi = {10.3847/1538-4357/aad55b},
archivePrefix = {arXiv},
       eprint = {1804.11163},
 primaryClass = {astro-ph.SR},
       adsurl = {https://ui.adsabs.harvard.edu/abs/2018ApJ...865...15S}
}

@ARTICLE{1961BAN....15..265B,
       author = {{Blaauw}, A.},
        title = "{On the origin of the O- and B-type stars with high velocities (the ``run-away'' stars), and some related problems}",
      journal = {\bain},
         year = 1961,
        month = may,
       volume = {15},
        pages = {265},
       adsurl = {https://ui.adsabs.harvard.edu/abs/1961BAN....15..265B}
}

@ARTICLE{2011MNRAS.411.2596S,
       author = {{Silva}, M.~D.~V. and {Napiwotzki}, R.},
        title = "{Ejection velocities of high Galactic latitude runaway stars}",
      journal = {\mnras},
         year = 2011,
        month = mar,
       volume = {411},
       number = {4},
        pages = {2596-2614},
          doi = {10.1111/j.1365-2966.2010.17864.x},
archivePrefix = {arXiv},
       eprint = {1010.3651},
 primaryClass = {astro-ph.SR},
       adsurl = {https://ui.adsabs.harvard.edu/abs/2011MNRAS.411.2596S}
}

@ARTICLE{2000ApJS..128..615M,
       author = {{Marietta}, E. and {Burrows}, Adam and {Fryxell}, Bruce},
        title = "{Type IA Supernova Explosions in Binary Systems: The Impact on the Secondary Star and Its Consequences}",
      journal = {\apjs},
         year = 2000,
        month = jun,
       volume = {128},
       number = {2},
        pages = {615-650},
          doi = {10.1086/313392},
archivePrefix = {arXiv},
       eprint = {astro-ph/9908116},
 primaryClass = {astro-ph},
       adsurl = {https://ui.adsabs.harvard.edu/abs/2000ApJS..128..615M}
}

@ARTICLE{2018MNRAS.479.2789B,
       author = {{Boubert}, D. and {Guillochon}, J. and {Hawkins}, K. and {Ginsburg}, I. and {Evans}, N.~W. and {Strader}, J.},
        title = "{Revisiting hypervelocity stars after Gaia DR2}",
      journal = {\mnras},
         year = 2018,
        month = sep,
       volume = {479},
       number = {2},
        pages = {2789-2795},
          doi = {10.1093/mnras/sty1601},
archivePrefix = {arXiv},
       eprint = {1804.10179},
 primaryClass = {astro-ph.GA},
       adsurl = {https://ui.adsabs.harvard.edu/abs/2018MNRAS.479.2789B}
}

@ARTICLE{2015RAA....15.1364L,
       author = {{Li}, Yin-Bi and {Luo}, A.-Li and {Zhao}, Gang and {Lu}, You-Jun and {Wei}, Peng and {Du}, Bing and {Li}, Xiang and {Zhao}, Yong-Heng and {Han}, Zhan-Wen and {Wang}, Bo and {Wu}, Yue and {Zhang}, Yong and {Hou}, Yong-Hui and {Wang}, Yue-Fei and {Yang}, Ming},
        title = "{19 low mass hypervelocity star candidates from the first data release of the LAMOST survey}",
      journal = {RAA},
         year = 2015,
        month = aug,
       volume = {15},
       number = {8},
          eid = {1364},
        pages = {1364},
          doi = {10.1088/1674-4527/15/8/018},
archivePrefix = {arXiv},
       eprint = {1506.01818},
 primaryClass = {astro-ph.GA},
       adsurl = {https://ui.adsabs.harvard.edu/abs/2015RAA....15.1364L}
}

@ARTICLE{2009ApJ...691L..63A,
       author = {{Abadi}, Mario G. and {Navarro}, Julio F. and {Steinmetz}, Matthias},
        title = "{An Alternative Origin for Hypervelocity Stars}",
      journal = {\apjl},
         year = 2009,
        month = feb,
       volume = {691},
       number = {2},
        pages = {L63-L66},
          doi = {10.1088/0004-637X/691/2/L63},
archivePrefix = {arXiv},
       eprint = {0810.1429},
 primaryClass = {astro-ph},
       adsurl = {https://ui.adsabs.harvard.edu/abs/2009ApJ...691L..63A}
}

@ARTICLE{2019MNRAS.483.2007E,
       author = {{Erkal}, Denis and {Boubert}, Douglas and {Gualandris}, Alessia and {Evans}, N. Wyn and {Antonini}, Fabio},
        title = "{A hypervelocity star with a Magellanic origin}",
      journal = {\mnras},
         year = 2019,
        month = feb,
       volume = {483},
       number = {2},
        pages = {2007-2013},
          doi = {10.1093/mnras/sty2674},
archivePrefix = {arXiv},
       eprint = {1804.10197},
 primaryClass = {astro-ph.GA},
       adsurl = {https://ui.adsabs.harvard.edu/abs/2019MNRAS.483.2007E}
}

@ARTICLE{2022ApJ...933L..13L,
       author = {{Li}, Hefan and {Du}, Cuihua and {Ma}, Jun and {Shi}, Jianrong and {Newberg}, Heidi Jo and {Piao}, Yunsong},
        title = "{60 Candidate High-velocity Stars Originating from the Sagittarius Dwarf Spheroidal Galaxy in Gaia EDR3}",
      journal = {\apjl},
         year = 2022,
        month = jul,
       volume = {933},
       number = {1},
          eid = {L13},
        pages = {L13},
          doi = {10.3847/2041-8213/ac786d},
archivePrefix = {arXiv},
       eprint = {2206.13002},
 primaryClass = {astro-ph.GA},
       adsurl = {https://ui.adsabs.harvard.edu/abs/2022ApJ...933L..13L}
}

@article{Baumgardt:2006jj,
    author = "Baumgardt, Holger and Gualandris, Alessia and Portegies Zwart, Simon",
    title = "{Ejection of Hyper-Velocity Stars from the Galactic Centre by Intermediate-Mass Black Holes}",
    eprint = "astro-ph/0607455",
    archivePrefix = "arXiv",
    doi = "10.1111/j.1365-2966.2006.10818.x",
    journal = {\mnras},
    volume = "372",
    pages = "174--182",
    year = "2006"
}

@article{Ryu:2022irs,
    author = "Ryu, Taeho and Perna, Rosalba and Pakmor, Ruediger and Ma, Jing-Ze and Farmer, Rob and de Mink, Selma E.",
    title = "{Close encounters of tight binary stars with stellar-mass black holes}",
    eprint = "2211.02734",
    archivePrefix = "arXiv",
    primaryClass = "astro-ph.HE",
    doi = "10.1093/mnras/stad079",
    journal = {\mnras},
    volume = "519",
    number = "4",
    pages = "5787--5799",
    year = "2023"
}

@ARTICLE{2008MNRAS.383...86O,
       author = {{O'Leary}, Ryan M. and {Loeb}, Abraham},
        title = "{Production of hypervelocity stars through encounters with stellar-mass black holes in the Galactic Centre}",
      journal = {\mnras},
         year = 2008,
        month = jan,
       volume = {383},
       number = {1},
        pages = {86-92},
          doi = {10.1111/j.1365-2966.2007.12531.x},
archivePrefix = {arXiv},
       eprint = {astro-ph/0609046},
 primaryClass = {astro-ph},
       adsurl = {https://ui.adsabs.harvard.edu/abs/2008MNRAS.383...86O}
}

@ARTICLE{1983ApJ...268..368E,
       author = {{Eggleton}, P.~P.},
        title = "{Aproximations to the radii of Roche lobes.}",
      journal = {\apj},
         year = 1983,
        month = may,
       volume = {268},
        pages = {368-369},
          doi = {10.1086/160960},
       adsurl = {https://ui.adsabs.harvard.edu/abs/1983ApJ...268..368E}
}

@ARTICLE{2012A&A...537A.128R,
       author = {{Rein}, H. and {Liu}, S.-F.},
        title = "{REBOUND: an open-source multi-purpose N-body code for collisional dynamics}",
      journal = {\aap},
         year = 2012,
        month = jan,
       volume = {537},
          eid = {A128},
        pages = {A128},
          doi = {10.1051/0004-6361/201118085},
archivePrefix = {arXiv},
       eprint = {1110.4876},
 primaryClass = {astro-ph.EP},
       adsurl = {https://ui.adsabs.harvard.edu/abs/2012A&A...537A.128R}
}

@ARTICLE{2015MNRAS.446.1424R,
       author = {{Rein}, Hanno and {Spiegel}, David S.},
        title = "{IAS15: a fast, adaptive, high-order integrator for gravitational dynamics, accurate to machine precision over a billion orbits}",
      journal = {\mnras},
         year = 2015,
        month = jan,
       volume = {446},
       number = {2},
        pages = {1424-1437},
          doi = {10.1093/mnras/stu2164},
archivePrefix = {arXiv},
       eprint = {1409.4779},
 primaryClass = {astro-ph.EP},
       adsurl = {https://ui.adsabs.harvard.edu/abs/2015MNRAS.446.1424R}
}

@ARTICLE{2019AJ....157..216W,
       author = {{Winters}, Jennifer G. and {Henry}, Todd J. and {Jao}, Wei-Chun and {Subasavage}, John P. and {Chatelain}, Joseph P. and {Slatten}, Ken and {Riedel}, Adric R. and {Silverstein}, Michele L. and {Payne}, Matthew J.},
        title = "{The Solar Neighborhood. XLV. The Stellar Multiplicity Rate of M Dwarfs Within 25 pc}",
      journal = {\aj},
         year = 2019,
        month = jun,
       volume = {157},
       number = {6},
          eid = {216},
        pages = {216},
          doi = {10.3847/1538-3881/ab05dc},
archivePrefix = {arXiv},
       eprint = {1901.06364},
 primaryClass = {astro-ph.SR},
       adsurl = {https://ui.adsabs.harvard.edu/abs/2019AJ....157..216W}
}

@ARTICLE{2022MNRAS.513..232N,
       author = {{Nandakumar}, Govind and {Hayden}, Michael R. and {Sharma}, Sanjib and {Buder}, Sven and {Asplund}, Martin and {Bland-Hawthorn}, Joss and {De Silva}, Gayandhi M. and {D'Orazi}, Valentina and {Freeman}, Ken C. and {Kos}, Janez and {Lewis}, Geraint F. and {Martell}, Sarah L. and {Schlesinger}, Katharine J. and {Lin}, Jane and {Simpson}, Jeffrey D. and {Zucker}, Daniel B. and {Zwitter}, Toma{\v{z}} and {Nordlander}, Thomas and {Casagrande}, Luca and {Lind}, Karin and {C{\^o}tar}, Klemen and {Stello}, Dennis and {Wittenmyer}, Robert A. and {Tepper-Garcia}, Thor},
        title = "{Combined APOGEE-GALAH stellar catalogues using the Cannon}",
      journal = {\mnras},
         year = 2022,
        month = jun,
       volume = {513},
       number = {1},
        pages = {232-255},
          doi = {10.1093/mnras/stac873},
archivePrefix = {arXiv},
       eprint = {2011.02783},
 primaryClass = {astro-ph.GA},
       adsurl = {https://ui.adsabs.harvard.edu/abs/2022MNRAS.513..232N}
}

@ARTICLE{2020MNRAS.499.1037R,
       author = {{Rojas-Arriagada}, Alvaro and {Zasowski}, Gail and {Schultheis}, Mathias and {Zoccali}, Manuela and {Hasselquist}, Sten and {Chiappini}, Cristina and {Cohen}, Roger E. and {Cunha}, Katia and {Fern{\'a}ndez-Trincado}, Jos{\'e} G. and {Fragkoudi}, Francesca and {Garc{\'\i}a-Hern{\'a}ndez}, D.~A. and {Geisler}, Doug and {Gran}, Felipe and {Lian}, Jianhui and {Majewski}, Steven and {Minniti}, Dante and {Monachesi}, Antonela and {Nitschelm}, Christian and {Queiroz}, Anna B.~A.},
        title = "{How many components? Quantifying the complexity of the metallicity distribution in the Milky Way bulge with APOGEE}",
      journal = {\mnras},
         year = 2020,
        month = nov,
       volume = {499},
       number = {1},
        pages = {1037-1057},
          doi = {10.1093/mnras/staa2807},
archivePrefix = {arXiv},
       eprint = {2007.13967},
 primaryClass = {astro-ph.GA},
       adsurl = {https://ui.adsabs.harvard.edu/abs/2020MNRAS.499.1037R}
}

@ARTICLE{2012AJ....143...57K,
       author = {{Kunder}, Andrea and {Koch}, Andreas and {Rich}, R. Michael and {de Propris}, Roberto and {Howard}, Christian D. and {Stubbs}, Scott A. and {Johnson}, Christian I. and {Shen}, Juntai and {Wang}, Yougang and {Robin}, Annie C. and {Kormendy}, John and {Soto}, Mario and {Frinchaboy}, Peter and {Reitzel}, David B. and {Zhao}, HongSheng and {Origlia}, Livia},
        title = "{The Bulge Radial Velocity Assay (BRAVA). II. Complete Sample and Data Release}",
      journal = {\aj},
         year = 2012,
        month = mar,
       volume = {143},
       number = {3},
          eid = {57},
        pages = {57},
          doi = {10.1088/0004-6256/143/3/57},
archivePrefix = {arXiv},
       eprint = {1112.1955},
 primaryClass = {astro-ph.SR},
       adsurl = {https://ui.adsabs.harvard.edu/abs/2012AJ....143...57K}
}

@ARTICLE{2014A&A...562A..66Z,
       author = {{Zoccali}, M. and {Gonzalez}, O.~A. and {Vasquez}, S. and {Hill}, V. and {Rejkuba}, M. and {Valenti}, E. and {Renzini}, A. and {Rojas-Arriagada}, A. and {Martinez-Valpuesta}, I. and {Babusiaux}, C. and {Brown}, T. and {Minniti}, D. and {McWilliam}, A.},
        title = "{The GIRAFFE Inner Bulge Survey (GIBS). I. Survey description and a kinematical map of the Milky Way bulge}",
      journal = {\aap},
         year = 2014,
        month = feb,
       volume = {562},
          eid = {A66},
        pages = {A66},
          doi = {10.1051/0004-6361/201323120},
archivePrefix = {arXiv},
       eprint = {1401.4878},
 primaryClass = {astro-ph.GA},
       adsurl = {https://ui.adsabs.harvard.edu/abs/2014A&A...562A..66Z}
}

@ARTICLE{2018A&A...616L...9M,
       author = {{Monari}, G. and {Famaey}, B. and {Carrillo}, I. and {Piffl}, T. and {Steinmetz}, M. and {Wyse}, R.~F.~G. and {Anders}, F. and {Chiappini}, C. and {Jan{\ss}en}, K.},
        title = "{The escape speed curve of the Galaxy obtained from Gaia DR2 implies a heavy Milky Way}",
      journal = {\aap},
         year = 2018,
        month = aug,
       volume = {616},
          eid = {L9},
        pages = {L9},
          doi = {10.1051/0004-6361/201833748},
archivePrefix = {arXiv},
       eprint = {1807.04565},
 primaryClass = {astro-ph.GA},
       adsurl = {https://ui.adsabs.harvard.edu/abs/2018A&A...616L...9M}
}

@ARTICLE{2002A&A...394..345F,
       author = {{Freitag}, M. and {Benz}, W.},
        title = "{A new Monte Carlo code for star cluster simulations. II. Central black hole and stellar collisions}",
      journal = {\aap},
         year = 2002,
        month = oct,
       volume = {394},
        pages = {345-374},
          doi = {10.1051/0004-6361:20021142},
archivePrefix = {arXiv},
       eprint = {astro-ph/0204292},
 primaryClass = {astro-ph},
       adsurl = {https://ui.adsabs.harvard.edu/abs/2002A&A...394..345F}
}

@ARTICLE{2024A&A...684A..35B,
       author = {{Britavskiy}, N. and {Renzo}, M. and {Naz{\'e}}, Y. and {Rauw}, G. and {Vynatheya}, P.},
        title = "{Tracing the evolution of short-period binaries with super-synchronous fast rotators}",
      journal = {\aap},
         year = 2024,
        month = apr,
       volume = {684},
          eid = {A35},
        pages = {A35},
          doi = {10.1051/0004-6361/202348484},
archivePrefix = {arXiv},
       eprint = {2401.11304},
 primaryClass = {astro-ph.SR},
       adsurl = {https://ui.adsabs.harvard.edu/abs/2024A&A...684A..35B}
}

@ARTICLE{2024AJ....167..225W,
       author = {{Wojtkowska}, Gabriela and {Poleski}, Rados{\l}aw},
        title = "{Verification of Hypervelocity Bulge Red Clump Stars}",
      journal = {\aj},
         year = 2024,
        month = may,
       volume = {167},
       number = {5},
          eid = {225},
        pages = {225},
          doi = {10.3847/1538-3881/ad3107},
archivePrefix = {arXiv},
       eprint = {2403.03311},
 primaryClass = {astro-ph.SR},
       adsurl = {https://ui.adsabs.harvard.edu/abs/2024AJ....167..225W}
}

@ARTICLE{2015ApJ...808L..12K,
       author = {{Kunder}, Andrea and {Rich}, R.~M. and {Hawkins}, K. and {Poleski}, R. and {Storm}, J. and {Johnson}, C.~I. and {Shen}, J. and {Li}, Z.-Y. and {Cordero}, M.~J. and {Nataf}, D.~M. and {Bono}, G. and {Walker}, A.~R. and {Koch}, A. and {De Propris}, R. and {Udalski}, A. and {Szyma{\'n}ski}, M.~K. and {Soszy{\'n}ski}, I. and {Pietrzy{\'n}ski}, G. and {Ulaczyk}, K. and {Wyrzykowski}, {\L}. and {Pietrukowicz}, P. and {Skowron}, J. and {Koz{\l}owski}, S. and {Mr{\'o}z}, P.},
        title = "{A High-velocity Bulge RR Lyrae Variable on a Halo-like Orbit}",
      journal = {\apjl},
         year = 2015,
        month = jul,
       volume = {808},
       number = {1},
          eid = {L12},
        pages = {L12},
          doi = {10.1088/2041-8205/808/1/L12},
archivePrefix = {arXiv},
       eprint = {1506.02664},
 primaryClass = {astro-ph.SR},
       adsurl = {https://ui.adsabs.harvard.edu/abs/2015ApJ...808L..12K}
}

@ARTICLE{2017MNRAS.467.1844R,
       author = {{Rossi}, Elena M. and {Marchetti}, T. and {Cacciato}, M. and {Kuiack}, M. and {Sari}, R.},
        title = "{Joint constraints on the Galactic dark matter halo and Galactic Centre from hypervelocity stars}",
      journal = {\mnras},
         year = 2017,
        month = may,
       volume = {467},
       number = {2},
        pages = {1844-1856},
          doi = {10.1093/mnras/stx098},
archivePrefix = {arXiv},
       eprint = {1608.02000},
 primaryClass = {astro-ph.GA},
       adsurl = {https://ui.adsabs.harvard.edu/abs/2017MNRAS.467.1844R}
}

@ARTICLE{2025ApJ...990..182W,
       author = {{Wu}, Yin and {Li}, Haining and {Huang}, Yang and {Xue}, Xiang-Xiang and {Zhao}, Gang},
        title = "{Milky Way Mass Through Escape Velocity Curve from LAMOST K Giants}",
      journal = {\apj},
         year = 2025,
        month = sep,
       volume = {990},
       number = {2},
          eid = {182},
        pages = {182},
          doi = {10.3847/1538-4357/adf2a4},
archivePrefix = {arXiv},
       eprint = {2510.18227},
 primaryClass = {astro-ph.GA},
       adsurl = {https://ui.adsabs.harvard.edu/abs/2025ApJ...990..182W}
}

@ARTICLE{2024MNRAS.528.5495L,
       author = {{Luna}, A. and {Marchetti}, T. and {Rejkuba}, M. and {Leigh}, N.~W.~C. and {Alonso-Garc{\'\i}a}, J. and {Valenzuela Navarro}, A. and {Minniti}, D. and {Smith}, L.~C.},
        title = "{New candidate hypervelocity red clump stars in the inner Galactic bulge}",
      journal = {\mnras},
         year = 2024,
        month = mar,
       volume = {528},
       number = {4},
        pages = {5495-5510},
          doi = {10.1093/mnras/stae128},
archivePrefix = {arXiv},
       eprint = {2401.05630},
 primaryClass = {astro-ph.GA},
       adsurl = {https://ui.adsabs.harvard.edu/abs/2024MNRAS.528.5495L}
}

@ARTICLE{2021A&A...649A.136K,
       author = {{Koppelman}, Helmer H. and {Helmi}, Amina},
        title = "{Determination of the escape velocity of the Milky Way using a halo sample selected based on proper motion}",
      journal = {\aap},
         year = 2021,
        month = may,
       volume = {649},
          eid = {A136},
        pages = {A136},
          doi = {10.1051/0004-6361/202038777},
archivePrefix = {arXiv},
       eprint = {2006.16283},
 primaryClass = {astro-ph.GA},
       adsurl = {https://ui.adsabs.harvard.edu/abs/2021A&A...649A.136K}
}

@ARTICLE{2019MNRAS.485.3514D,
       author = {{Deason}, Alis J. and {Fattahi}, Azadeh and {Belokurov}, Vasily and {Evans}, N. Wyn and {Grand}, Robert J.~J. and {Marinacci}, Federico and {Pakmor}, R{\"u}diger},
        title = "{The local high-velocity tail and the Galactic escape speed}",
      journal = {\mnras},
         year = 2019,
        month = may,
       volume = {485},
       number = {3},
        pages = {3514-3526},
          doi = {10.1093/mnras/stz623},
archivePrefix = {arXiv},
       eprint = {1901.02016},
 primaryClass = {astro-ph.GA},
       adsurl = {https://ui.adsabs.harvard.edu/abs/2019MNRAS.485.3514D}
}

@ARTICLE{2015A&A...576L..14Z,
       author = {{Ziegerer}, E. and {Volkert}, M. and {Heber}, U. and {Irrgang}, A. and {G{\"a}nsicke}, B.~T. and {Geier}, S.},
        title = "{Candidate hypervelocity stars of spectral type G and K revisited}",
      journal = {\aap},
         year = 2015,
        month = apr,
       volume = {576},
          eid = {L14},
        pages = {L14},
          doi = {10.1051/0004-6361/201526052},
archivePrefix = {arXiv},
       eprint = {1503.04164},
 primaryClass = {astro-ph.SR},
       adsurl = {https://ui.adsabs.harvard.edu/abs/2015A&A...576L..14Z}
}

@ARTICLE{2014ApJ...780....7P,
       author = {{Palladino}, Lauren E. and {Schlesinger}, Katharine J. and {Holley-Bockelmann}, Kelly and {Allende Prieto}, Carlos and {Beers}, Timothy C. and {Lee}, Young Sun and {Schneider}, Donald P.},
        title = "{Hypervelocity Star Candidates in the SEGUE G and K Dwarf Sample}",
      journal = {\apj},
         year = 2014,
        month = jan,
       volume = {780},
       number = {1},
          eid = {7},
        pages = {7},
          doi = {10.1088/0004-637X/780/1/7},
archivePrefix = {arXiv},
       eprint = {1308.3495},
 primaryClass = {astro-ph.GA},
       adsurl = {https://ui.adsabs.harvard.edu/abs/2014ApJ...780....7P}
}

@article{Verberne:2024fag,
    author = "Verberne, Sill and Rossi, Elena Maria and Koposov, Sergey E. and Marchetti, Tommaso and Kuijken, Konrad and Penoyre, Zephyr and Evans, Fraser A. and Souropanis, Dimitris and Tohill, Cl{\'a}r-Br{\'\i}d",
    title = "{Improved constraints on Galactic Centre ejection of hypervelocity stars based on novel search method}",
    eprint = "2406.14134",
    archivePrefix = "arXiv",
    primaryClass = "astro-ph.GA",
    doi = "10.1093/mnras/stae1888",
    journal = {\mnras},
    volume = "533",
    number = "3",
    pages = "2747--2761",
    year = "2024"
}

@ARTICLE{annurev:/content/journals/10.1146/annurev-astro-082214-122230,
       author = {{Brown}, Warren R.},
        title = "{Hypervelocity Stars}",
      journal = {\araa},
         year = 2015,
        month = aug,
       volume = {53},
        pages = {15-49},
          doi = {10.1146/annurev-astro-082214-122230}
}

@misc{Claude2026,
  author       = {{Anthropic}},
  title        = {Claude},
  year         = {2026},
  howpublished = {https://www.anthropic.com/claude},
  note         = {Large language model}
}

@ARTICLE{2008ApJ...688.1060H,
       author = {{Howard}, Christian D. and {Rich}, R. Michael and {Reitzel}, David B. and {Koch}, Andreas and {De Propris}, Roberto and {Zhao}, HongSheng},
        title = "{The Bulge Radial Velocity Assay (BRAVA). I. Sample Selection and a Rotation Curve}",
      journal = {\apj},
         year = 2008,
       volume = {688},
       number = {2},
        pages = {1060-1077},
          doi = {10.1086/592106}
}



\appendix

\section{Binary Star Distribution}
\label{secapp:binary}

The distribution of binary stars used in the simulation code is based off the bulge and disk present-day mass functions (PDMF) inferred from the IMF presented in~\cite{2001ApJ...554.1274C,2003PASP..115..763C}. Above $1~ M_\odot$, where the lifetime of a main sequence star is less than the age of the Milky Way $\sim 10 \textrm{ Gyr}$, we implement for the disk PDMF the observed power law $M^{-4.7}$ of~\cite{2017MNRAS.470.1360B}. For the bulge, the mass distribution is simply truncated above $1~M_\odot$ due to negligible rates of star formation in the bulge.

Normalizing these distributions into a probability density and enforcing continuity at $1~M_\odot$, the disk stellar PDMF is taken to be
\begin{alignat}{2}
    p(M) =& \frac{0.541}{M}\exp\left[-\frac{\left[\log_{10} \left(M/0.079\,M_\odot\right)\right]^2}{2(0.69)^2}\right],~~~&&0.079<M\leq 1 \\
    p(M) =& \frac{0.151}{M_\odot} \left(\frac{M}{M_\odot}\right)^{-4.7},~~~&& 1<M<50~,
\end{alignat}
and the bulge stellar PDMF is taken to be
\begin{equation}
    p(M) = \frac{0.564}{M}\exp\left[-\frac{\left[\log_{10} \left(M/0.079\,M_\odot\right)\right]^2}{2(0.69)^2}\right],~~~0.079<M\leq 1~.
\end{equation}
With these distributions, the observed disk mass of $\sim 4.1\times10^{10} M_\odot$ and bulge mass of $\sim 1.5\times10^{10} M_\odot$ gives a total stellar count $N_*$ of $1.3\times10^{11}$ and $5.3\times10^{10}$ respectively.

The primary mass $M_1$ is drawn from these mass functions, and the star is retained as a binary with probability given by the multiplicity function of \citet{2021ApJS..253...32W}
\begin{equation}
\label{eq:multfrac}
    f_m(M) = c_1 \tanh{(c_2 M + c_3)}~,
\end{equation}
with $c_1=1$, $c_2 = 0.31$, $c_3 = 0.18$. In practice, this acts as a rejection criterion on each primary star, and acts to bias the primary star mass towards larger values. The average multiplicity $\langle f_m\rangle = \int dM p(M) f_m(M)$ is $\simeq 0.26$ for the bulge and $0.27$ for the disk, which results in the total number of binaries $N_{\rm bin}= N_* \langle f_m\rangle /(1+\langle f_m\rangle)$ of approximately $1.1\times10^{10}$ for the bulge and $2.7\times10^{10}$ for the disk.

The remaining parameters of the binary are then drawn following the process of \cite{2017ApJS..230...15M} with some minor alterations. The distribution of the orbital period depends only on the primary mass, and is thus drawn next. Conditioned on the period, the mass ratio and eccentricity are then randomly selected from their distributions, from which the semi-major axis is computed via Kepler's law.

The period distribution can be modeled by the following piecewise function in $\log{P}$ with P in units of days,
\begin{equation}
\label{eq:flogp}
    f_{\log P} =
    \begin{cases}
        f_{1}, & 0.2 \leq \log P < 1 \\[3pt]
        f_{1} + \dfrac{\log P - 1}{1.7 - \Delta} & \\
        \quad \times\left(f_{2.7} - f_{1} - \alpha\Delta\right), & 1 \leq \log P < 2.7 - \Delta \\[3pt]
        f_{2.7} + \alpha(\log P - 2.7), & 2.7 - \Delta \leq \log P < 2.7 + \Delta \\[3pt]
        f_{2.7} + \alpha\Delta + \dfrac{\log P - 2.7 - \Delta}{2.8 - \Delta} & \\
        \quad \times\left(f_{5.5} - f_{2.7} - \alpha\Delta\right), & 2.7 + \Delta \leq \log P < 5.5 \\[3pt]
        f_{5.5}\,\exp\left[-0.3(\log P - 5.5)\right], & 5.5 \leq \log P < 8
    \end{cases}
\end{equation}
Here $\alpha = 0.018$ and $\Delta = 0.7$, and the exponential tail results in the suppression of wide binaries.  \cite{2017ApJS..230...15M} find the fit parameters for $M_1 \geq 0.8~M_\odot$ to be
\begin{align}
\label{eq:fpquad}
    &f_{1} = 0.020 + 0.04 L + 0.07 L^2~, \nonumber \\
    &f_{2.7} = 0.039 + 0.07 L + 0.01 L^2~, \\
    &f_{5.5} = 0.078 - 0.05 L + 0.04 L^2~, \nonumber
\end{align}
where $L \equiv \log_{10}(M_1/M_\odot)$. For $0.079 M_\odot < M_1<0.6 M_\odot$, we linearly fit these functions to match the inferred period distribution from observations of M-dwarf binaries in \citet{2019AJ....157..216W} up to the upper mass of the sample $0.6 M_\odot$,
\begin{align}
\label{eq:fplow}
    &f_{1} = 0.0135 + 0.0077 L~, \nonumber \\
    &f_{2.7} = 0.0558 + 0.0316 L~, \\
    &f_{5.5} = 0.0761 + 0.0430 L~. \nonumber
\end{align}
Between these two mass ranges, $0.6 M_\odot < M_1 < 0.8 M_\odot$, the functions are interpolated between the two schemes,
\begin{align}
\label{eq:fpbridge}
    &f_{1} = 0.0206 + 0.0397 L~, \nonumber \\
    &f_{2.7} = 0.0195 - 0.1317 L~, \\
    &f_{5.5} = 0.0962 + 0.1338 L~. \nonumber
\end{align}
These distributions are then normalized, transforming them into proper probability distributions for the period.

\begin{table*}
\centering
\caption{Mass-ratio power-law exponents of equation~\eqref{eq:qdist}, following
\citet{2017ApJS..230...15M}.}
\label{tab:gammas}
\begin{tabular}{lllll}
\hline
$M_1$ & $\log P$ & $\gamma_{\rm smallq}$ & $\log P$ & $\gamma_{\rm largeq}$ \\
\hline
$M_1 < 2~M_\odot$ & all & $0.3$ & $\log P < 5$ & $-0.5$ \\
 & & & $\log P > 5$ & $-0.5 - 0.3(\log P - 5)$ \\
\hline
$2 \leq M_1 < 5~M_\odot$ & $\log P < 2.5$ & $0.2$ & $\log P < 1$ & $-0.5$ \\
 & $2.5 < \log P < 5.5$ & $0.2 - 0.3(\log P - 2.5)$ & $1 < \log P < 4.5$ & $-0.5 - 0.2(\log P - 1)$ \\
 & $\log P > 5.5$ & $-0.7 - 0.2(\log P - 5.5)$ & $4.5 < \log P < 6.5$ & $-1.2 - 0.4(\log P - 4.5)$ \\
 & & & $\log P > 6.5$ & $-2.0$ \\
\hline
$M_1 \geq 5~M_\odot$ & $\log P < 1$ & $0.4$ & $\log P < 1$ & $-0.5$ \\
 & $1 < \log P < 3$ & $0.4 + 0.1(\log P - 1)$ & $1 < \log P < 2$ & $-0.5 - 0.9(\log P - 1)$ \\
 & $3 < \log P < 6$ & $0.6 - 0.1(\log P - 3)$ & $2 < \log P < 4$ & $-1.4 - 0.3(\log P - 2)$ \\
 & $\log P > 6$ & $0.3$ & $\log P > 4$ & $-2.0$ \\
\hline
\end{tabular}
\end{table*}

Using the value of the period, the mass ratio $q\equiv M_2/M_1$ is selected from a broken power law distribution, with an additional
population of nearly equal mass companions at the top of the range,
\begin{equation}
\label{eq:qdist}
    p(q) = c(P)\times
    \begin{cases}
        \left(\frac{q}{q_{\rm min}}\right)^{\gamma_{\rm smallq}}, & q_{\rm min} < q < 0.3 \\[8pt]
        \left(\frac{0.3}{q_{\rm min}}\right)^{\gamma_{\rm smallq}}\left(\frac{q}{0.3}\right)^{\gamma_{\rm largeq}}, & 0.3 < q < 0.95 \\[8pt]
        \left(\frac{0.3}{q_{\rm min}}\right)^{\gamma_{\rm smallq}}\left(\frac{q}{0.3}\right)^{\gamma_{\rm largeq}} + p_{q,{\rm exc}}, & 0.95 < q < 1~,
    \end{cases}
\end{equation}
with $q_{\rm min} = \max(0.1,\, 0.079\,M_\odot/M_1)$ to exclude extreme mass ratios and ensure the secondary is at least an M-dwarf star. The exponents $\gamma_{\rm smallq}$ and $\gamma_{\rm largeq}$ are functions of both the period and the primary mass, whose values are listed in Table~\ref{tab:gammas}. Between $0.95<q<1$, a twin excess probability is included to take into account the prevalence of equal mass close binaries~\citep{2017ApJS..230...15M},
\begin{equation}
\label{eq:pqexc}
\begin{aligned}
    &p_{q,{\rm exc}} = \frac{F_{\rm twin}\left(0.3/q_{\rm min}\right)^{\gamma_{\rm smallq}}}{(\gamma_{\rm largeq}+1)(1-F_{\rm twin})\,0.3^{\gamma_{\rm largeq}}} \\
    &\quad\times
    \begin{cases}
        20\,(1 - 0.3^{\gamma_{\rm largeq}+1}), & q_{\rm min} < 0.3 \\[4pt]
        20\,(1 - q_{\rm min}^{\gamma_{\rm largeq}+1}), & 0.3 < q_{\rm min} < 0.95 \\[4pt]
        \dfrac{1 - q_{\rm min}^{\gamma_{\rm largeq}+1}}{1-q_{\rm min}}, & q_{\rm min} > 0.95~.
    \end{cases}
\end{aligned}
\end{equation}
The strength of the excess is characterized by $F_{\rm twin}$,
\begin{equation}
\label{eq:ftwin}
    F_{\rm twin}(M_1, P) =
    \begin{cases}
        F_{\log P<1}, & \log P < 1 \\[4pt]
        F_{\log P<1}\left(1 - \dfrac{\log P - 1}{\log P_{\rm twin} - 1}\right), & 1 \leq \log P < \log P_{\rm twin} \\[4pt]
        0, & \log P \geq \log P_{\rm twin}~,
    \end{cases}
\end{equation}
with
\begin{equation}
    F_{\log P<1} = 0.30 - 0.15 \log_{10}\!\left(\frac{M_1}{M_\odot}\right)~,
\end{equation}
up to the period cut-off,
\begin{equation}
\label{eq:ftwinpars}
\begin{aligned}
    \log P_{\rm twin} &=
    \begin{cases}
        8.0 - M_1/M_\odot, & M_1 \leq 6.5~M_\odot \\
        1.5, & M_1 > 6.5~M_\odot~.
    \end{cases}
\end{aligned}
\end{equation}

With these definitions, the normalization $c(P)$ of equation~\eqref{eq:qdist} can be calculated,
\begin{equation}
\label{eq:cP}
    c(P)^{-1} =
    \begin{cases}
        &\scalebox{0.9}{$\displaystyle
        \dfrac{0.3^{\gamma_{\rm smallq}+1} - q_{\rm min}^{\gamma_{\rm smallq}+1}}{(\gamma_{\rm smallq}+1)\, q_{\rm min}^{\gamma_{\rm smallq}}}
        + \dfrac{\left(0.3/q_{\rm min}\right)^{\gamma_{\rm smallq}}\left(1 - 0.3^{\gamma_{\rm largeq}+1}\right)}{(\gamma_{\rm largeq}+1)(1-F_{\rm twin})\,0.3^{\gamma_{\rm largeq}}}$}, \\  & q_{\rm min} < 0.3 \\[12pt]
        &\dfrac{\left(0.3/q_{\rm min}\right)^{\gamma_{\rm smallq}}\left(1 - q_{\rm min}^{\gamma_{\rm largeq}+1}\right)}{(\gamma_{\rm largeq}+1)(1-F_{\rm twin})\,0.3^{\gamma_{\rm largeq}}},~q_{\rm min} > 0.3~.
    \end{cases}
\end{equation}
The second case applies for $M_1 \leq 0.263~M_\odot$, where $q_{\rm min}$ exceeds $0.3$.

The eccentricity then follows a simple power law distribution, $p(e) \propto e^{\eta}$, where $e$ is the eccentricity and the exponent $\eta$ depends on both the period and the primary mass,
\begin{equation}
\label{eq:etainterp}
    \eta =
    \begin{cases}
        0.6 - \dfrac{0.7}{\log P - 0.5}, & M_1 < 3~M_\odot \\[6pt]
        \dfrac{7 - M_1/M_\odot}{4}\left(0.6 - \dfrac{0.7}{\log P - 0.5}\right) & \\
        \quad + \dfrac{M_1/M_\odot - 3}{4}\left(0.9 - \dfrac{0.2}{\log P - 0.5}\right), & 3 \leq M_1 < 7~M_\odot \\[6pt]
        0.9 - \dfrac{0.2}{\log P - 0.5}, & M_1 \geq 7~M_\odot~.
    \end{cases}
\end{equation}
Wider binaries and more massive primary stars tend towards a thermal distribution (i.e. $\eta = 1$), whereas tighter binaries become more circular due to tidal friction. In the limit $\eta \xrightarrow{} -1$, the probability distribution becomes spiked at $e=0$ (i.e. circular orbit). For each mass range, equation~\eqref{eq:etainterp} sets a value $\log P_{\rm circ}$ below which all orbits are circular,
\begin{equation}
\label{eq:logpcirc}
    \log P_{\rm circ}(M_1) =
    \begin{cases}
        0.9375, & M_1 < 3~M_\odot \\[8pt]
        0.5 + \dfrac{4.3 - 0.5\,M_1/M_\odot}{5.5 + 0.3\,M_1/M_\odot}, & 3 \leq M_1 < 7~M_\odot \\[10pt]
        0.6053, & M_1 \geq 7~M_\odot~.
    \end{cases}
\end{equation}
Finally, each drawn binary is checked to be physically viable by imposing two requirements on its size. Taking the radius of each star to be $R=0.8 (M/M_\odot)^{0.7}$, the first condition is that the separation at periastron must be greater than the combined radii, $R_1 + R_2 < a(1-e)$. Additionally, we redraw the eccentricities of binaries that lie within their mutual Roche limit using the Eggleton approximation, Eq.~\eqref{eq:roche}. The set of drawn and derived parameters $(M_1, M_2, P, e, a)$ fully specifies the binary itself, with the selection of scattering-related parameters described in Sec.~\ref{sec:numerical}.

\section{Black Hole Distribution}
\label{secapp:blackhole}

The Galactic population of stellar-mass BHs can be estimated by the number of suitable progenitors from the IMF \citep{2018MNRAS.473.1186E}, since a sufficiently massive main sequence star at the end of its lifetime leaves behind a compact remnant with
metallicity-dependent mass $M_{\rm BH}$. The cumulative distribution function of the BH masses can thus be found by integrating over the IMF above the progenitor mass threshold $M_{\rm min}$,
\begin{equation}
\label{eq:nbhcount}
    N_{\rm BH}(>M_{\rm BH}) = N_* \int P(Z) \int_{M_{\rm min}(M_{\rm BH},Z)}^{150\,M_\odot} \xi(M')\, dM'\, dZ~,
\end{equation}
where $\xi$ is the initial mass function averaged over the star-forming history, with a Salpeter-like high-mass slope of $2.3$ \citep{1955ApJ...121..161S,2003PASP..115..763C}, $N_*$ is the total number of stars, and $P(Z)$ is its metallicity distribution. However, evaluating
equation~\eqref{eq:nbhcount} for the Milky Way requires its star formation history along with the measured metallicity distributions of the disk and bulge \citep{2021ApJ...911L..23C, 2022MNRAS.513..232N,2020MNRAS.499.1037R} and could be quite complicated.

Rather than carry out this calculation for the Milky Way, we find it more reliable to adopt the relic BH mass function of \citet{2022ApJ...924...56S}, who perform the equivalent calculation including binary formation channels. We convert their $z=0$ mass function (Fig. 5 in their paper) into a probability density for $6.1 \leq M_{\rm BH} \leq 176~M_\odot$, from which we draw the BH masses. The resulting population is concentrated below ${\sim}50~M_\odot$ (i.e. below the mass gap), with a sparse tail extending to $\sim150~M_\odot$ and a mean mass of $20.7~M_\odot$. The total relic BH mass is taken to be a fraction $0.08$ of the total stellar mass, resulting in a BH number $N_{\rm BH} \approx 5.8\times10^{7}$ in the bulge and $N_{\rm BH} \approx 1.6\times10^{8}$ in the disk. Although most of the high-velocity ejections in our simulations involve BHs of $\sim 10-30 M_\odot$ where the population density is highest, the high mass tail does generate some scattering events.

Furthermore, we assume the BHs trace the stellar density and share its kinematics, drawing their velocities from the same isotropic
Maxwellian distributions as the binaries (see Appendix~\ref{secapp:collision}).

\section{Kinematic Parameters}
\label{secapp:collision}

Here we compute the distribution functions of the collision parameters, $v_{\rm bin}$, $v_{\rm BH}$, their relative angle $\cos\theta$ and the relative velocity $v_{\rm rel}$ that specify the initial kinematics of the three-body collision. Specifics about the various angles and remaining parameters used in the simulation are in Section~\ref{sec:numerical}.

For both the bulge and disk populations, BHs and binary stars are assumed to share the same isotropic Maxwellian velocity distributions with velocity dispersion $\sigma$. The distributions are cut off above their fiducial escape velocities taken to be $650$ km/s in the disk and $800$ km/s in the bulge (near the upper end of each $v_{\rm esc}$ range), and the parameters used for the simulation are shown in Table~\ref{tab:params}. All quantities are assumed constant over the bulge and disk, chosen to be representative of their values at ``average'' radii $\sim 0.7$ kpc and $\sim 4$ kpc for the bulge and disk respectively \citep{2016ARA&A..54..529B}.

We first draw the binary peculiar velocity from the Maxwellian cumulative and density distributions
\begin{equation}
\label{eq:maxwell}
\begin{aligned}
    F(v_{\rm bin}) &= {\rm erf}\left(\frac{v_{\rm bin}}{\sqrt{2}\sigma}\right)
        - \sqrt{\frac{2}{\pi}}\,\frac{v_{\rm bin}}{\sigma}\,e^{-v_{\rm bin}^2/2\sigma^2}~,\\
    f(v_{\rm bin}) &= \sqrt{\frac{2}{\pi}}\,\frac{v_{\rm bin}^2}{\sigma^3}\,e^{-v_{\rm bin}^2/2\sigma^2}~,
\end{aligned}
\end{equation}
truncated at the fiducial $v_{\rm esc}$. In practice, the cumulative distributions in this section are directly used for the parameter drawing, while the density functions are more useful for deriving the next distribution. The relative velocity can be related to the binary velocity, BH velocity $v_{\rm BH}$ and their relative angle $\theta$, with $\theta=0$ representing a head-on encounter,
\begin{equation}
\label{eq:vrel}
    v_{\rm rel} = \sqrt{v_{\rm BH}^2 + v_{\rm bin}^2 + 2 v_{\rm BH} v_{\rm bin} \cos\theta}~.
\end{equation}
Inverting this relation gives the approach angle
\begin{equation}
\label{eq:costheta}
    \cos\theta = \frac{v_{\rm rel}^2 - v_{\rm bin}^2 - v_{\rm BH}^2}{2 v_{\rm BH} v_{\rm bin}}~.
\end{equation}

Rather than drawing $v_{\rm BH}$ and $\cos\theta$ directly, we draw $v_{\rm rel}$ first and then the angle afterward, from which the BH velocity is computed via Eq.~\eqref{eq:vrel}. The reason for this ordering is that the encounter rates scale with $v_{\rm rel}$, and drawing it before the other quantities makes this weighting simpler. Integrating the Maxwellian distribution for BH velocity and integrating out the trivial azimuthal angle gives the distribution of $v_{\rm rel}$ for a given $v_{\rm bin}$,
\begin{equation}
\label{eq:Fvrel}
\begin{aligned}
    F(v_{\rm rel}|v_{\rm bin}) &= \frac{1}{\sqrt{2\pi}\sigma^3}
        \int_{-1}^{1} d\cos\theta \int_{0}^{\infty} dv_{\rm BH}\, v_{\rm BH}^2\,
        e^{-v_{\rm BH}^2/2\sigma^2}\;
        \\ &\times\Theta\left(\frac{v_{\rm rel}^2 - v_{\rm bin}^2 - v_{\rm BH}^2}{2 v_{\rm BH} v_{\rm bin}} - \cos\theta\right) \\
    &= \frac{1}{2}\left[{\rm erf}\left(\frac{v_{\rm rel}+v_{\rm bin}}{\sqrt{2}\sigma}\right)
        + {\rm erf}\left(\frac{v_{\rm rel}-v_{\rm bin}}{\sqrt{2}\sigma}\right)\right]
        \\ &+ \frac{\sigma}{\sqrt{2\pi}\,v_{\rm bin}}
        \left[e^{-(v_{\rm rel}+v_{\rm bin})^2/2\sigma^2} - e^{-(v_{\rm rel}-v_{\rm bin})^2/2\sigma^2}\right]~,
\end{aligned}
\end{equation}
where $\Theta$ is the Heaviside function. The corresponding density is then
\begin{equation}
\label{eq:fvrel}
    f(v_{\rm rel}|v_{\rm bin}) = \frac{1}{\sqrt{2\pi}\sigma}\,\frac{v_{\rm rel}}{v_{\rm bin}}
        \left(e^{-(v_{\rm rel}-v_{\rm bin})^2/2\sigma^2} - e^{-(v_{\rm rel}+v_{\rm bin})^2/2\sigma^2}\right)~.
\end{equation}
The larger the relative velocity between the binary and the BH, the more frequent the encounters. This is not reflected in equation~\eqref{eq:fvrel}, which is weighted per pair rather than per encounter. To account for this effect, we follow the simple method of \citet{2002A&A...394..345F} where a drawn pair $(v_{\rm bin}, v_{\rm rel})$ is kept with probability $v_{\rm rel}/2v_{\rm esc}$ and redrawn otherwise.

\begin{figure*}
    \renewcommand{\thefigure}{D\arabic{figure}}
    \centering
    \includegraphics[width=0.49\textwidth]{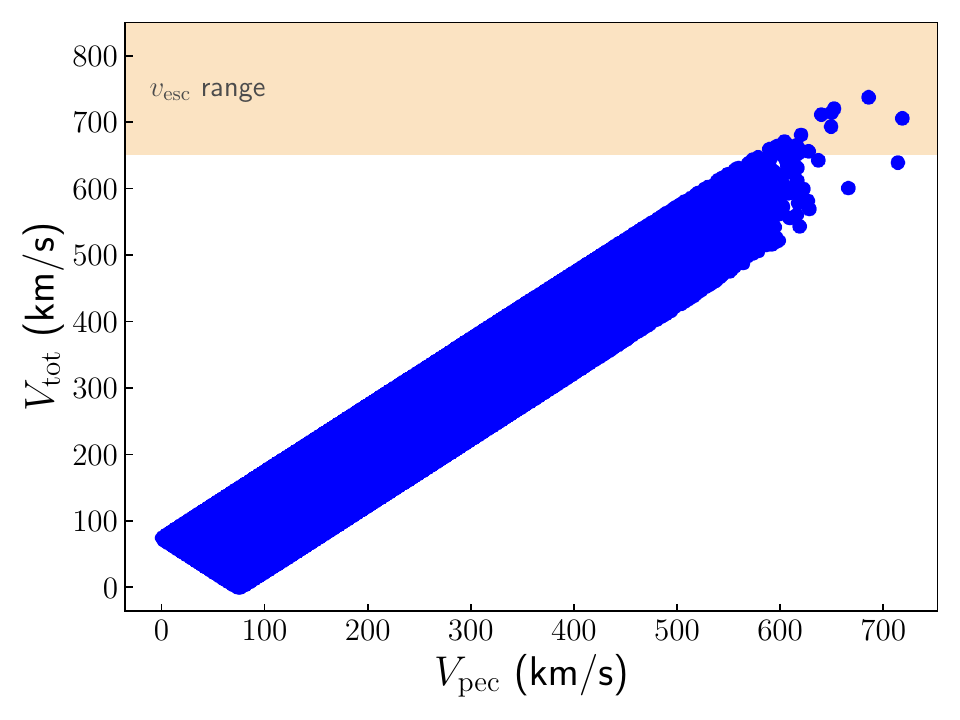}
    \includegraphics[width=0.49\textwidth]{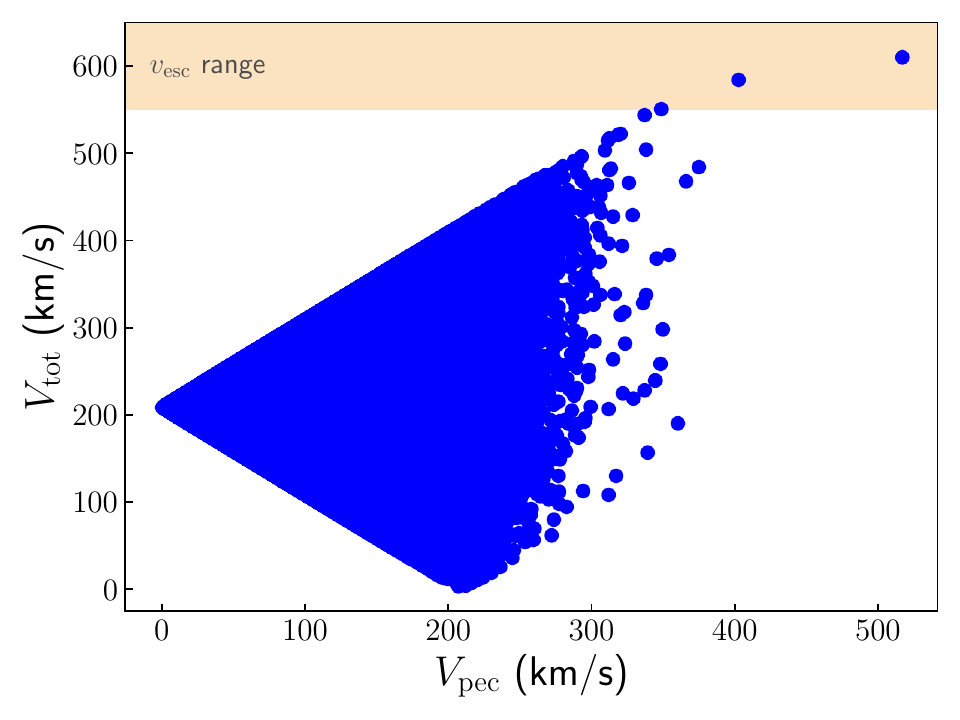}
    \caption{Total velocity $v_{\rm tot}$ plotted against peculiar velocity $v_{\rm pec}$ for stars scattered in BH-single star encounters, in the bulge (left) and disk (right), each from 10 million simulated encounters. The width of the scatter in each plot corresponds to their respective $v_{\rm rot}$.}
    \label{fig:vtotvpecstar}
\end{figure*}

Using the conditional distribution for the relative velocity derived above, the angular distribution can be found via Bayes' theorem,
\begin{equation}
\label{eq:bayes}
    f(\cos\theta|v_{\rm rel}, v_{\rm bin}) =
    \frac{f(v_{\rm rel}|\cos\theta, v_{\rm bin})\, f(\cos\theta|v_{\rm bin})}{f(v_{\rm rel}|v_{\rm bin})}~.
\end{equation}
If $v_{\rm rel}<v_{\rm bin}$, then the BH velocity must be roughly along the direction of the binary velocity. In this case, the range of $\cos \theta$ is restricted to $-1\leq \cos\theta \leq \cos \theta_c \equiv -\sqrt{1 - v_{\rm rel}^2/v_{\rm bin}^2}$. Besides this consideration, an isotropic angular distribution results in a uniform distribution of $\cos \theta$ over the allowed range,
\begin{equation}
\label{eq:costhetaprior}
    f(\cos\theta|v_{\rm bin}) =
    \begin{cases}
        \dfrac{1}{2}, & -1 \le \cos\theta \le 1,\ v_{\rm rel} > v_{\rm bin} \\[8pt]
        \dfrac{1}{1+\cos\theta_c}, & -1 \le \cos\theta \le \cos\theta_c,\ v_{\rm rel} < v_{\rm bin}~.
    \end{cases}
\end{equation}
Furthermore if $v_{\rm rel} > v_{\rm bin}$, a given $(v_{\rm rel}, \cos\theta)$ corresponds to
one value of $v_{\rm BH}$, but for $v_{\rm rel} < v_{\rm bin}$ it corresponds to
two roots,
\begin{equation}
\label{eq:vpm}
    v_{\pm} = -v_{\rm bin}\cos\theta \pm \sqrt{v_{\rm rel}^2 - v_{\rm bin}^2 \sin^2\theta}~.
\end{equation}
Next, we derive $F(v_{\rm rel}|\cos\theta,v_{\rm bin})$ by performing the integral in equation~\eqref{eq:Fvrel} with $\cos\theta$ fixed,
\begin{equation}
\label{eq:Fvrelcos}
\begin{aligned}
    &F(v_{\rm rel}|\cos\theta, v_{\rm bin}) = \\
    &\quad\begin{cases}
        {\rm erf}\!\left(\dfrac{v_+}{\sqrt{2}\sigma}\right)
        - \sqrt{\dfrac{2}{\pi}}\,\dfrac{v_+}{\sigma}\, e^{-v_+^2/2\sigma^2},
        & v_{\rm rel} > v_{\rm bin} \\[10pt]
        \begin{aligned}[t]
            &{\rm erf}\!\left(\frac{v_+}{\sqrt{2}\sigma}\right)
             - {\rm erf}\!\left(\frac{v_-}{\sqrt{2}\sigma}\right) \\
            &\;+ \sqrt{\frac{2}{\pi}}\,\frac{1}{\sigma}
             \left(v_- e^{-v_-^2/2\sigma^2} - v_+ e^{-v_+^2/2\sigma^2}\right),
        \end{aligned}
        & v_{\rm rel} < v_{\rm bin}~.
    \end{cases}
\end{aligned}
\end{equation}
Taking the derivative gives the density for $v_{\rm rel}$,
\begin{equation}
\begin{aligned}
\label{eq:fvrelcos}
    f(v_{\rm rel}|\cos\theta, v_{\rm bin}) =&
    \sqrt{\frac{2}{\pi}}\,
    \frac{v_{\rm rel}}{\sigma^3\sqrt{v_{\rm rel}^2 - v_{\rm bin}^2\sin^2\theta}} \\ & \times
    \begin{cases}
        v_+^2\, e^{-v_+^2/2\sigma^2}, & v_{\rm rel} > v_{\rm bin} \\[8pt]
        v_-^2 e^{-v_-^2/2\sigma^2} + v_+^2 e^{-v_+^2/2\sigma^2},
        & v_{\rm rel} < v_{\rm bin}~.
    \end{cases}
\end{aligned}
\end{equation}

These distributions can then be plugged in to the RHS of equation~\eqref{eq:bayes} to give the distribution of $\cos \theta$ given $v_{\rm rel}$ and $v_{\rm bin}$,
\begin{equation}
\label{eq:fcostheta}
\begin{aligned}
    f(\cos\theta|v_{\rm rel}, v_{\rm bin}) = {}&
    \frac{v_{\rm bin}}{\sigma^2\sqrt{v_{\rm rel}^2 - v_{\rm bin}^2\sin^2\theta}} \frac{1}{e^{\frac{-(v_{\rm rel}-v_{\rm bin})^2}{2\sigma^2}}- e^{\frac{-(v_{\rm rel}+v_{\rm bin})^2}{2\sigma^2}}} \\
    &\times
    \begin{cases}
        v_+^2 e^{-v_+^2/2\sigma^2}, & v_{\rm rel} > v_{\rm bin} \\[6pt]
        v_-^2 e^{-v_-^2/2\sigma^2} + v_+^2 e^{-v_+^2/2\sigma^2},
        & v_{\rm rel} < v_{\rm bin}~.
    \end{cases}
\end{aligned}
\end{equation}
For use in the initialization scheme, it is more convenient to consider the integrated cumulative distribution,
\begin{equation}
\label{eq:Fcostheta}
\begin{aligned}
    &F(\cos\theta|v_{\rm rel}, v_{\rm bin}) = {}
    \frac{1}{e^{-(v_{\rm rel}-v_{\rm bin})^2/2\sigma^2}
            - e^{-(v_{\rm rel}+v_{\rm bin})^2/2\sigma^2}} \\
    &\times
    \begin{cases}
        e^{-v_+^2/2\sigma^2} - e^{-(v_{\rm rel}+v_{\rm bin})^2/2\sigma^2},
        & v_{\rm rel} > v_{\rm bin} \\[8pt]
        \begin{aligned}[t]
            &e^{-v_+^2/2\sigma^2} - e^{-v_-^2/2\sigma^2} \\
            &+ e^{-(v_{\rm rel}-v_{\rm bin})^2/2\sigma^2}
             - e^{-(v_{\rm rel}+v_{\rm bin})^2/2\sigma^2},
        \end{aligned}
        & v_{\rm rel} < v_{\rm bin}~.
    \end{cases}
\end{aligned}
\end{equation}
When $v_{\rm rel} < v_{\rm bin}$ there are two BH velocities, equation~\eqref{eq:vpm}, and we pick one with probability proportional to its Maxwellian weight $v_\pm^2 e^{-v_\pm^2/2\sigma^2}$.

\section{Single-Star Scattering}
\label{secapp:single}

In addition to the binary channel presented in the body of this paper, scattering between BHs and single stars could also produce unbound and high velocity stars. To evaluate the importance of three-body scattering in ejecting high velocity stars, we simulate in analogous manner the single star scattering and contrast the results. In general, the setup is similar to that of the binary, except that much fewer parameters need to be drawn (e.g. $e$, $P$, $q$ are excluded). Where applicable, the same parameters in Table~\ref{tab:params} are used, and the sampling of the BH mass function and kinematic parameters (with $v_{\rm star}$ replacing $v_{\rm bin}$) is done similarly. One notable modification is that the multiplicity test of equation~\eqref{eq:multfrac} is reversed, so that a star drawn from the PDMF is kept with probability $1 - f_m(M)$.

Unlike the binary simulation, two-body scattering has an exact solution so that no numerical integration is needed. The magnitude of the relative velocity $v_{\rm rel}$ is conserved, and is rotated in the $\mathbf{v}_{\rm rel}$-$\mathbf{b}$ plane by the deflection angle
\begin{equation}
\tan\frac{\chi}{2} = \frac{G(M + M_{\rm BH})}{b\,v_{\rm rel}^2}~.
\end{equation}
The peculiar velocity of the scattered star can be computed as
\begin{equation}
v_{\rm pec}^2 = v_{\rm star}^2 + \Delta v^2 - 2\,v_{\rm star}\,\Delta v\left(\sin\frac{\chi}{2}\cos\phi + \cos\frac{\chi}{2}\sin\phi\cos\psi\right)~,
\end{equation}
where $\Delta v = 2 v_{\rm rel} \sin(\chi/2)\, M_{\rm BH}/(M + M_{\rm BH})$ is the speed gained by the star in its initial rest frame. The total velocity $v_{\rm tot}$ then follows by adding the rotational velocity, with its relative orientation drawn isotropically as in Sec.~\ref{sec:numerical}.

The encounter rate for BH-single stars is analogous to equation~\eqref{eq:encrate}, with the number of binaries replaced by that of single stars, $N_{*}(1-\langle f_m\rangle)/(1+\langle f_m\rangle)$, so that the rate becomes $\Gamma\,(1-\langle f_m\rangle)/\langle f_m\rangle \simeq 1.5\times10^{-2}$ and $6\times10^{-4}~{\rm yr}^{-1}$ for the bulge and disk respectively (roughly 3 times larger than the binary rate). As with the binary simulation, a total of $10$ million encounters were simulated for each of the bulge and disk.

We plot $v_{\rm tot}$ vs. $v_{\rm pec}$ of the scattered star for the bulge and disk populations in Fig.~\ref{fig:vtotvpecstar}. The high velocity stars produced by this type of scattering reach velocities up to $\sim700$ km/s in the bulge and $\sim600$ km/s in the disk, mostly in the lower end of the ``unbound'' range. Considering the higher total encounter rate compared to BH-binary scattering, BH-single star scattering produces more possible runaway stars at the lower end of the escape range, but none above $750$ km/s, where only BH-binary scattering contributes. Overall, the scattering in the bulge is very similar between single star and binary scattering since they rely on essentially the same mechanism, but differs for the disk where binary dynamics are more important.

\bsp	
\label{lastpage}
\end{document}